\documentclass[aps,twocolumn,nofootinbib,superscriptaddress,preprintnumbers,pra,10pt,floatfix]{revtex4-1}

\usepackage[utf8]{inputenc}

\usepackage{float}
\usepackage{amsmath,amssymb}
\usepackage{hyperref}
\usepackage{graphicx}
\usepackage{enumitem}
\usepackage{mathtools}
\usepackage{multirow}
\usepackage{braket}
\usepackage{xcolor}

\usepackage{colortbl} % Always load before 'arydshln'. Otherwise, vertical dashed lines in tables disappear
\definecolor{Gray}{gray}{0.95}
\definecolor{RGray}{gray}{0.90}
\definecolor{CGray}{gray}{0.92}

\definecolor{RevisionBlue}{HTML}{005B9A}
\definecolor{ReviewAmber}{HTML}{8A4700}
\newif\ifshowchanges
\showchangestrue
\newif\ifshowauthornotes
\showauthornotestrue

\newcommand{\bs}{\mathbf}
\newcommand{\beq}{\begin{eqnarray}}
\newcommand{\eeq}{\end{eqnarray}}

\newcommand{\real}{{\sf I}\kern-.12em{\sf R}}
\newcommand{\comp}{{\sf I}\kern-.50em{\sf C}}
\newcommand{\unity}{{\sf I}\kern-.54em{\sf 1}}

\newcommand{\tr}{\mbox{Tr}}

\makeatletter
\g@addto@macro\bfseries{\boldmath}
\makeatother

\makeatletter
\renewcommand\paragraph{\@startsection{paragraph}{4}{\z@}%
                                    {3.25ex \@plus1ex \@minus.2ex}%
                                    {-1em}%
                                    {\normalfont\normalsize\bfseries}}
\makeatother

\allowdisplaybreaks
\begin{document}

\preprint{}
\preprint{}

\title{New results on $J/\psi\to \eta_c\gamma$ and $J/\psi\to \eta_ce^+e^-$ }

\author{Damir Be\v{c}irevi\'c}
%\email{damir.becirevic@ijclab.in2p3.fr}
\affiliation{IJCLab, P\^ole Th\'eorie (Bat.~210), CNRS/IN2P3 et Universit\'e, Paris-Saclay, 91405 Orsay, France}
\author{Roberto Di~Palma} 
\affiliation{Dipartimento di Matematica e Fisica, Universit\`a  Roma Tre and INFN, Sezione di Roma Tre, Via della Vasca Navale 84, I-00146 Rome, Italy}
\author{Roberto Frezzotti} 
\affiliation{Dipartimento di Fisica and INFN, Universit\`a di Roma ``Tor Vergata",\\ Via della Ricerca Scientifica 1, I-00133 Roma, Italy}
\author{Giuseppe Gagliardi} 
\affiliation{Istituto Nazionale di Fisica Nucleare, Sezione di Roma Tre,\\ Via della Vasca Navale 84, I-00146 Rome, Italy}

\author{Vittorio Lubicz} 
\affiliation{Dipartimento di Matematica e Fisica, Universit\`a  Roma Tre and INFN, Sezione di Roma Tre, Via della Vasca Navale 84, I-00146 Rome, Italy}

\author{Francesco Sanfilippo}
\affiliation{Istituto Nazionale di Fisica Nucleare, Sezione di Roma Tre,\\ Via della Vasca Navale 84, I-00146 Rome, Italy}
\author{Nazario Tantalo} 
\affiliation{Dipartimento di Fisica and INFN, Universit\`a di Roma ``Tor Vergata",\\ Via della Ricerca Scientifica 1, I-00133 Roma, Italy}
\author{Guido Tempestilli} 
\affiliation{Dipartimento di Matematica e Fisica, Universit\`a  Roma Tre and INFN, Sezione di Roma Tre, Via della Vasca Navale 84, I-00146 Rome, Italy}

\begin{abstract}
\vspace{5mm}
We present the results of our extensive lattice QCD study of the quark-connected hadronic matrix element relevant to the
 $J/\psi\to \eta_c\gamma$ and $J/\psi\to \eta_c e^+e^-$ decay modes. With our results we obtain $\Gamma(J/\psi\to \eta_c\gamma) = 2.175(29)$~keV, and $\Gamma(J/\psi\to \eta_c e^+e^-) = 13.22(18)$~eV.
 A comparison with the literature, as well as with recent experimental
 studies of these decays, is provided too. In the process we also computed the hyperfine splitting between the two lightest charmonia, and the decay
 constant $f_{\eta_c}$, which allowed us to obtain the $\eta_c$-pole contribution to $J/\psi \to f\bar f\gamma$, where $f$ is a massive neutral fermion, such as a sterile neutrino or a dark matter particle. 
\vspace{3mm}
\end{abstract}

\maketitle

%%%%%%%%%%%%%%%%%%%%%%%%%%%%%%%%%%%%%%%%
\section{Introduction}\label{sec:intro}
%%%%%%%%%%%%%%%%%%%%%%%%%%%%%%%%%%%%%%%%

One of the benchmark radiative decays  of quarkonia is $J/\psi \to \eta_c\gamma$. Owing to the smallness of the mass difference between the initial and final quarkonia,
the photon emerging from this decay is very soft, which makes the experimental measurement of the corresponding decay rate very challenging. Indeed, the first experimental result, $\mathcal{B}(J/\psi \to \eta_c\gamma) = (1.27\pm 0.36)\%$~\cite{Gaiser:1985ix}, turned out to be much smaller than predicted by the constituent quark models~\cite{Godfrey:1985xj}, which then stimulated theorists to compute relativistic corrections and develop various theoretical tools~\cite{Sucher:1978wq,Khodjamirian:1983gd} to get as close to a realistic QCD estimate as possible. The measurement at CLEO-c, however, pointed towards a larger branching fraction, $\mathcal{B}(J/\psi \to \eta_c\gamma) = (2.00\pm 0.31)\%$~\cite{CLEO:2008pln}, while the result reported by the KEDR experiment was even larger, $\mathcal{B}(J/\psi \to \eta_c\gamma) = (3.40\pm 0.33)\%$~\cite{Anashin:2014wva}, making the experimental situation unclear. 
Owing to the lack of a detailed analysis of systematic uncertainties, however, the latter result was not included in the PDG average~\cite{ParticleDataGroup:2026mpi}. Very recently, the following results have been obtained at the BESIII charm factory~\cite{BESIII:2024rex,BESIII:2025vdn}: 
\begin{align}
\mathcal{B}(J/\psi \to \eta_c\gamma)\mathcal{B}(\eta_c\to \gamma\gamma)=(5.23\pm 0.40)\times 10^{-6}\,,\\
\mathcal{B}(J/\psi \to \eta_c\gamma)\mathcal{B}(\eta_c\to p\bar p)=(2.11\pm 0.07)\times 10^{-5}\,.
\end{align}
Combining these results with the estimate
$\mathcal{B}(\eta_c\to \gamma\gamma)
\mathcal{B}(\eta_c\to p\bar p)
=(2.1\pm 0.3)\times 10^{-7}$,
obtained by averaging earlier experimental measurements,
the BESIII Collaboration finds~\cite{BESIII:2025vdn}
\begin{align}
\mathcal{B}(J/\psi \to \eta_c\gamma) = (2.29\pm 0.19)\%\,.
\end{align}
On the theory side, the effective theory of nonrelativistic QCD has been developed to capture various sources of corrections to the infinite heavy-quark-mass limit~\cite{pNRQCD}, but it is difficult to obtain from it a reliable numerical result for $\mathcal{B}(J/\psi \to \eta_c\gamma)$. Clearly, a lattice QCD (LQCD) computation is needed to get a reliable theoretical estimate of the form factor that parametrizes the relevant hadronic matrix element. The first detailed LQCD computation was reported in Ref.~\cite{lattice-radiative-1}, and it was followed by a number of studies in which the effects of full QCD were progressively included. The most extensive study so far, based on $N_\mathrm{f}=2+1+1$ staggered dynamical quarks, was reported in Ref.~\cite{Colquhoun:2023zbc} (see also Ref.~\cite{Donald:2012hpqcd}), while a study with a Wilson-type (twisted mass) regularization of the quark action, but with $N_\mathrm{f}=2$ sea quark flavors, was presented in Ref.~\cite{Becirevic:2012dc}. In this paper we report on the results obtained by using twisted mass QCD on the lattice with $N_\mathrm{f}=2+1+1$ dynamical quarks and five different lattice spacings.
In addition to the on-shell photon case, we also provide results for the virtual photon, which in the Standard Model governs $\mathcal{B}(J/\psi \to \eta_c e^+e^-)$, a decay very recently observed and measured by BESIII~\cite{BESIII:2026gtl}, 
\begin{align}
\frac{\mathcal{B}(J/\psi \to \eta_c e^+e^-)}{\mathcal{B}(J/\psi \to \eta_c\gamma)} = (0.65\pm 0.07)\,\%\,,
\end{align}
to which we will compare our lattice results. 
Since the computation of the matrix elements involves the evaluation of the masses of the initial and final quarkonium states, we were also able to extract the hyperfine splitting $\Delta = m_{J/\psi}- m_{\eta_c}$. Finally, besides the mass of $\eta_c$, from the two-point correlation functions we also computed the decay constant $f_{\eta_c}$, which is needed to address the $\eta_c$-pole contribution to $J/\psi \to \gamma + \mathrm{invisible}$. That contribution is absent in the Standard Model, but it can be significant if the invisible particles are massive neutral fermions, and it was not discussed in the recent lattice study of $J/\psi \to \nu\bar \nu\gamma$~\cite{Meng:2026ckc}. In this way the potentially measured $\mathcal{B}(J/\psi \to \gamma + \mathrm{invisible})$ can be better exploited in searches for the effects of physics beyond the Standard Model. 

The remainder of this paper is organized as follows: 
In Sec.~\ref{sec:definitions} we define the relevant hadronic matrix element and outline the strategy of our lattice computation that allows us to extract the form factor and monitor its dependence on $q^2$. Details of our lattices and the physical results can be found in Sec.~\ref{sec:lattices}. Phenomenological implications of our results are discussed in Sec.~\ref{sec:pheno}, where we also discuss the general decomposition of the hadronic tensor relevant to $J/\psi \to \gamma + \mathrm{invisible}$ and emphasize the $\eta_c$-pole contribution, which becomes important when the invisible particles are massive neutral fermions. 
Our findings are briefly summarized in Sec.~\ref{sec:summary}.

%%%%%%%%%%%%%%%%%%%%%%%%%%%%%%%%%%%%%%%%
\section{Definitions and computational strategy\label{sec:definitions}}
%%%%%%%%%%%%%%%%%%%%%%%%%%%%%%%%%%%%%%%%
Let us first define the hadronic matrix element that is the main subject of this work.
The matrix element relevant to the $J/\psi \to \eta_c\gamma^{(\ast)}$ decay is expressed in terms of the hadronic form factor as
\begin{align}
\label{eq:FFV}
\langle \eta_{c}(k) | J_{\rm em}^{\mu} | J/\psi(p,\epsilon)\rangle = Q_{c}\frac{4 \hat{V}(q^{2})}{m_{\eta_{c}}+m_{J/\psi}}\varepsilon^{\mu\alpha\beta\gamma}k_{\alpha}p_{\beta}\epsilon_{\gamma}, 
\end{align}
where $\epsilon_\mu$ is the polarization vector of $J/\psi$, $Q_c=2/3$ is the electric charge of the charm quark, 
and $\hat{V}(q^{2})$ is the form factor, which depends on $q^2=(p-k)^2$. The latter takes values $q^2 \in [4m_e^2, (m_{J/\psi}-m_{\eta_c})^2]$ in the case of $J/\psi \to \eta_c e^+e^-$, while $q^2=0$ for the on-shell photon, i.e. for $J/\psi \to \eta_c \gamma$. As usual, the electromagnetic current is given by $ J_{\rm em}^{\mu} = \sum_f Q_f \bar q_f \gamma^\mu q_f$, where $f$ runs over all of the quark flavors. 

As is well known, the extraction of the above hadronic matrix element on the lattice proceeds through the computation of the corresponding two- and three-point correlation functions, namely 
\begin{align}
\label{eq:2pts}
\begin{split}
&C_2^{\eta_c}(t,\bs{k}) = \sum_{\mathbf{x}} e^{i\mathbf{k}\mathbf{x}} \langle 0 | \mathcal{O}_{\eta_c}(\mathbf{x}, t) \mathcal{O}_{\eta_c}^\dagger (\mathbf{0}, 0) | 0 \rangle, \cr
&C_2^{J/\psi}(t) \equiv C_{kk}^{J/\psi}(t) = \sum_{\mathbf{x}} \langle 0 | \mathcal{O}_{k}(\mathbf{x}, t) \mathcal{O}_{k}^\dagger(\mathbf{0}, 0) | 0 \rangle, \cr
&C_{\text{3}}^{ij}(t_{\psi}, t_{J};\bs{k}) = \cr 
 &\sum_{\mathbf{x}, \mathbf{y}, \mathbf{z}} e^{i\mathbf{k}(\mathbf{x}- \mathbf{y})} \langle 0 | \mathcal{O}_{\eta_c}(\mathbf{x}, 0) J^{i}_{\rm em}(\mathbf{y}, -t_{J}) \mathcal{O}^{j\dagger}(\mathbf{z}, -t_{\psi}) | 0 \rangle~,
\end{split}
\end{align}
where, instead of the local interpolating operators $\mathcal{O}_{\eta_c} = \bar c\gamma_5 c$ and $\mathcal{O}_{k} = \bar c \gamma_k c$ ($k=1,2,3$), we use the smeared ones, which is necessary to
 increase the overlap with the ground states of our quarkonia. In other words, we use~\cite{Gattringer:2010zz,Gusken:1989ad}: 
\begin{align}
\label{eq:smear_etac}
\begin{split}
\mathcal{O}_{\eta_{c}}(\mathbf{x},t) &= \sum_{\mathbf{y}}\bar{c}(\mathbf{x},t) G_{t}^{n}(\mathbf{x},\mathbf{y}) \gamma^{5} c(\mathbf{y},t) \,,  \cr
\mathcal{O}_k(\mathbf{x},t) &= \sum_{\mathbf{y}}\bar{c}(\mathbf{x},t) G_{t}^{n}(\mathbf{x},\mathbf{y}) \gamma_{k} c(\mathbf{y},t) \,,  
\end{split}
\end{align}
where $n$ is an integer, and the kernel of the so-called Gaussian smearing is
\begin{align}
\label{eq:G_def}
G_{t}(\mathbf{x},\mathbf{y}) = \frac{1}{1+ 6\kappa}\bigl[ \delta_{\mathbf{x},\mathbf{y}} + \kappa H_{t}(\mathbf{x},\mathbf{y})    \bigr]\,,
\end{align}
with $\kappa$ being a smearing parameter 
and 
\begin{align}
\label{eq:H}
H_{t}(\mathbf{x}, \mathbf{y}) = \sum_{\mu=1}^{3}\bigl[ U^{\star}_{\mu}(\mathbf{x},t)\delta_{\mathbf{x}+\hat{\mu},\mathbf{y}} + U^{\star\dagger}_{\mu}(\mathbf{x}-\hat{\mu},t)\delta_{\mathbf{x}-\hat{\mu},\mathbf{y}}    \bigr]\,,
\end{align}
where the smeared links $U^{\star}_{\mu}(x)$ are defined in Refs.~\cite{Becirevic:2012dc,APE:1987ehd}. 
The smearing parameters have been fixed to the values reported in a separate study~\cite{DiPalma:2024jsp}.

One of the main obstacles in the computation of the relevant hadronic matrix element is the smallness of the mass splitting between the initial and final charmonia, i.e. the hyperfine splitting $\Delta = m_{J/\psi}-m_{\eta_c}$, measured to be $\Delta^\mathrm{exp} = 112.8(3)$~MeV~\cite{ParticleDataGroup:2026mpi}. We work in the $J/\psi$ rest frame, and in order to reach the on-shell photon ($q^2=0$) the (three-)momentum given to $\eta_c$ must be
\begin{align}
\label{eq:onshell_mom_Jpsi}
|\bs{k}|= \frac{ m_{J/\psi}^{2} - m_{\eta_{c}}^{2}}{2m_{J/\psi}} \simeq 111~{\rm MeV}~,
\end{align}
which is very small for our periodic lattices, on which the smallest momentum is $k_\mathrm{min}=2\pi/L\approx 250$~MeV, with $L$ being the spatial extent of our lattices.
To circumvent that difficulty we proceed as in our previous publications~\cite{Becirevic:2025ocx,Becirevic:2025idm,Becirevic:2026gaf} and use twisted boundary conditions~\cite{deDivitiis:2004kq,Bedaque:2004kc,Sachrajda:2004mi}, which amounts to computing the charm-quark propagator connecting the electromagnetic current and the $\eta_c$ source in a {\em twisted} gauge field configuration, 
\begin{align}
\label{eq:twisted_gauge}
U_\mu(x) \rightarrow U^\theta_\mu (x) = e^{i\pi a\theta_{\mu} / L} U_\mu(x), \quad  \theta_\mu = (0, \vec{\theta})\,,
\end{align}
where the angle $\vec{\theta}$ is set to
\begin{align}
\vec{\theta}=( 0, 0 , \theta_{z}^{c}) , \qquad \theta_{z}^{c} = \frac{L}{\pi}k_{z}~, 
\end{align}
where we chose the kinematics so that the spatial momentum is given to $\eta_c$ along the $z$-axis. Clearly, this allows us to set $\theta_{z}^{c}$ to any value we want, and therefore to probe momenta smaller than $k_\mathrm{min}$.
To determine the normalization $\hat V(0)$ and the $q^2$-slope ($\alpha_V$) of the form factor, 
\begin{equation}
\hat V(q^2) = \hat V(0) (1 + \alpha_V \, q^2)\,,
\end{equation}
we consider the following kinematics: $|\bs{p}|=0$ and $|\bs{k}| = k_z$, with
\begin{align}
\label{eq:moms}
k_z\in\{  1.2\times 10^{-3}, 125,250,500\}~{\rm MeV}.
\end{align}

On each ensemble, the twist angle is chosen to reproduce these momenta
in physical units. In the $J/\psi$ rest frame, continuum kinematics
gives\footnote{All quoted values of $q^2$, including those for individual
ensembles, are evaluated using the experimental $J/\psi$ and $\eta_c$
masses~\cite{ParticleDataGroup:2026mpi}.}
\begin{align}
\label{eq:q2}
q^2 = m_{J/\psi}^2 + m_{\eta_c}^2
      - 2m_{J/\psi}\sqrt{m_{\eta_c}^2+|\bs{k}|^2}\,.
\end{align}
One of these virtualities lies in the physical timelike region,
while the other three are spacelike, including one very close to
$q^{2}=0$. These kinematics allow us to determine both $\hat{V}(0)$
and the slope $\alpha_V$.
Let us remind the reader that the asymptotic behavior of the two-point correlation functions reads: 
\begin{align}
\label{eq:2pt_asympt}
\begin{split}
&C_2^{\eta_c}(t,\bs{k}) \stackrel{t\gg 0}{\xrightarrow{\hspace{6mm}}} \frac{|Z_{\eta_c}(\bs{k})|^2}{2 E_{\eta_c}(\bs{k})} \\
&\qquad\times\left( e^{-E_{\eta_c}(\bs{k}) t} + e^{-E_{\eta_c}(\bs{k}) (T-t)} \right) + \ldots, \\
&C_2^{J/\psi}(t) \stackrel{t\gg 0}{\xrightarrow{\hspace{6mm}}} \frac{|Z_{J/\psi}|^2}{2 m_{J/\psi}} \\
&\qquad\times\left( e^{-m_{J/\psi} t} + e^{-m_{J/\psi} (T-t)} \right) + \ldots,
\end{split}
\end{align}
with $E_{\eta_c}(\bs{k})=\sqrt{m_{\eta_c}^2 + |\bs{k}|^2}$. The matrix element~\eqref{eq:FFV} is obtained by considering 
\begin{align}
\label{eq:C3tilde}
\widetilde C_3(t_\psi, t_J; k_z) 
=
&e^{m_{J/\psi}(t_\psi - t_J)} e^{E_{\eta_c}(\bs{k}) t_J} \frac{2E_{\eta_c}(\bs{k})}{ Z_{\eta_c}(\bs{k})}  \frac{2m_{J/\psi}}{Z_{J/\psi}} \times\cr
& \frac{1}{4Q_c}\left[ C_{\text{3}}^{12}(t_{\psi}; t_{J},k_z)-C_{\text{3}}^{21}(t_{\psi}; t_{J}, k_z)\right]\,,
\end{align}  
which, for large time separations, leads to   
\begin{align}
\label{eq:11}
\widetilde C_3(t_\psi, t_J; k_z)
\xrightarrow[t_J \gg 0]{t_\psi - t_J \gg 0}  \, 
\frac{2 m_{J/\psi}\, k_z}{m_{J/\psi} + m_{\eta_c} } \hat V(q^2)\,.
\end{align}  
The momenta in Eq.~\eqref{eq:moms} include the very small value
$k_z\equiv\varepsilon=1.2$~keV, which allows us to determine
$\hat V(q_\mathrm{max}^2)$ at zero recoil through the numerical
derivative
\begin{equation}
\label{eq:12}
\lim_{\varepsilon\to0}
\frac{\widetilde C_3(\varepsilon)-\widetilde C_3(0)}{\varepsilon}
=
\frac{2m_{J/\psi}}{m_{J/\psi}+m_{\eta_c}}
\hat V(q_\mathrm{max}^2)\,.
\end{equation}
For this purpose, we also compute the three-point function at
$k_z=0$. The evaluations at $k_z=\varepsilon$ and $k_z=0$ use exactly
the same gauge configurations and stochastic sources, allowing
correlated statistical fluctuations to cancel in their difference.
This is essential for a precise determination of the derivative and hence of $\hat{V}(q^{2}_{\rm max})$.
We checked that the value of $\hat V(q_\mathrm{max}^2)$ remains
stable, within our statistical accuracy, by further decreasing $\varepsilon$.

%%%%%%%%%%%%%%%%%%%%%%%%%%%%%%%%%%%%%%%%
\section{Lattice details and results\label{sec:lattices}}
%%%%%%%%%%%%%%%%%%%%%%%%%%%%%%%%%%%%%%%%
For our lattice QCD computation we use the gauge field configurations produced by 
the Extended Twisted Mass  Collaboration (ETMC) with $N_{f}=2+1+1$ dynamical Wilson-Clover twisted mass fermions. This framework guarantees 
the automatic $\mathcal{O}(a)$ improvement of physical observables~\cite{Frezzotti:2003ni,Frezzotti:2004wz}. Basic information on the
five lattice ensembles used in this work is provided in Table~\ref{tab:simudetails}, and further details can be found in 
Ref.~\cite{ExtendedTwistedMass:2024nyi}. The quark action has the form:
\begin{multline}
\label{eq:tm_action}
S=\sum_{f=u,d,s,c}\sum_x \bar q_f(x)
\Bigl[\gamma_\mu\bar\nabla_\mu[U]\\
-i r_f\gamma^5\bigl(W^{\rm cl}[U]+m_{\rm cr}\bigr)
+m_f\Bigr]q_f(x)\,.
\end{multline}
where $W^{\rm cl}[U]$ is the Wilson-Clover term~\cite{Sheikholeslami:1985ij}, $m_{\rm cr}$ is the critical mass, $m_{f}$ is the mass of the quark of flavor 
$f$ (with $m_{u}=m_{d}=m_{l}$), and $r_{f}=\pm 1$ is the sign of the twisted-Wilson parameter for the flavor $f$ ($r_{u,c}= -r_{d,s}=1$). 
At each lattice spacing, the charm quark mass $m_{c}$ has been tuned to reproduce $m_{D_{s}}= 1967~{\rm MeV}$.
\begin{table}[t]
\begin{ruledtabular}
\begin{tabular}{lccccc}
\textrm{ID} & $L/a$ & $a$ \textrm{fm} & $am_{c}$ & $N_{g}$ & $N_{s}$ \\
\colrule
\textrm{A48} & $48$ & 0.0907(5) &  $0.262(3)$ & $303$ & $32$ \\
\textrm{B64} & $64$ & 0.07948(11) & $0.2313(5)$  & $203$ & $8$ \\
\textrm{C80} & $80$ & 0.06819(14)   & $0.1985(6)$  & $609$ & $4$ \\
\textrm{D96} & $96$ & 0.05685(9)    &  $0.1647(4)$  &  $150$ & $8$ \\
\textrm{E112} & $112$ & 0.04892(11)  &  $0.1415(5)$  &  $523$ & $16$ 
\end{tabular}
\end{ruledtabular}
\caption{\small $N_{f}=2+1+1$ ETMC gauge ensembles used in this work. Information provided includes: 
spatial extent in lattice units ($L/a$), the lattice spacing $a$, the bare charm quark mass $am_{c}$, the number of gauge configurations $N_{g}$, and the number $N_s$ of (spin and color diluted) stochastic sources
used to compute the relevant two- and three-point correlation functions. With the exception of A48,
which corresponds to a pion mass $m_{\pi}\simeq 175~{\rm MeV}$, all the ensembles have been generated at the physical
values of the light, strange and charm quark masses. \label{tab:simudetails}}
\end{table}
\subsection{Hyperfine splitting}
Let us first discuss the results obtained from the two-point
correlation functions.
The two-point correlation functions in Eq.~\eqref{eq:2pts}
contain both quark-connected and quark-disconnected Wick contractions.
In this work, we neglect the latter and compute only the dominant
connected contribution. To represent this contribution, we introduce
a second valence charm field $c'$, with the same bare mass as $c$,
and replace the flavor-diagonal interpolating operators
$\bar c\Gamma c$ by $\bar c'\Gamma c$, where $\Gamma=\gamma_5$
or $\gamma_k$ for the pseudoscalar and vector channels, respectively.
Since $c$ and $c'$ are distinct valence fields, the resulting
two-point functions contain only connected Wick contractions.

\begin{figure}[t!]
\centering
\includegraphics[width=.98\linewidth]{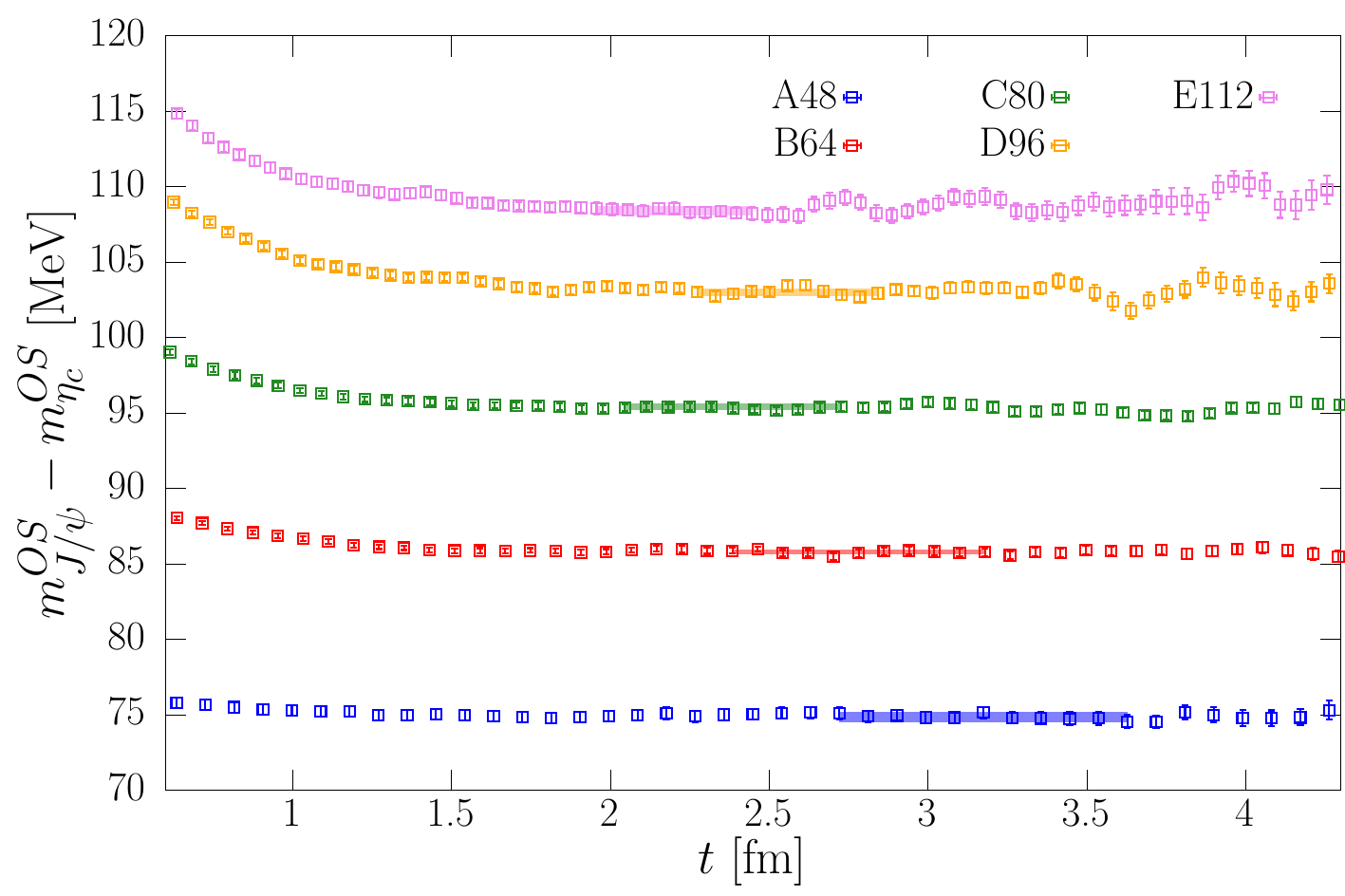}
\caption{\small  
Hyperfine splitting $\Delta = m_{J/\psi}-m_{\eta_c}$ as computed from the difference of effective masses on our lattices with OS regularization of the valence quarks. 
The fit to a constant on each plateau is highlighted, and the resulting values are collected in Eq.~\eqref{eq:Dofa}.}
\label{fig:A1} 
\end{figure}

\begin{figure}[t!]
\centering
\includegraphics[width=.98\linewidth]{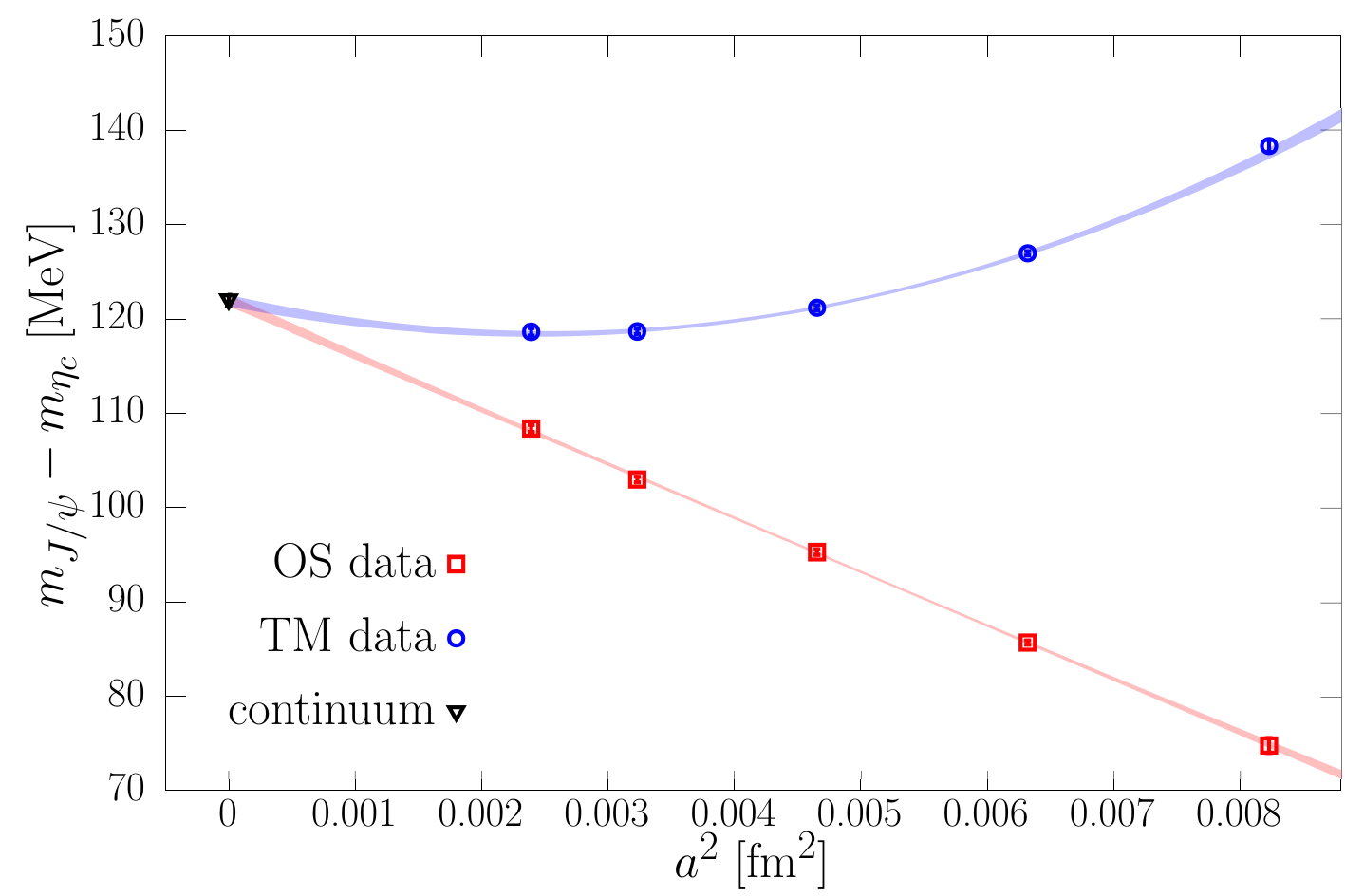}
\caption{\small  
Continuum extrapolation of the hyperfine splitting obtained on our lattices with the two regularizations of the valence quarks (TM and OS). The common continuum limit gives the value in Eq.~\eqref{eq:hyp}. }
\label{fig:3} 
\end{figure}

Within this construction, the twisted-Wilson parameters
$r_c$ and $r_{c'}$ can be chosen independently. We therefore
compute the connected correlators using two different
discretizations: $r_{c'}=-r_c$, corresponding to the twisted-mass
(TM) regularization, and $r_{c'}=r_c$, corresponding to the
Osterwalder--Seiler (OS) regularization. The two choices share
the same continuum limit but differ by $O(a^2)$ cutoff effects.
Further details on this construction can be found in
Ref.~\cite{Becirevic:2026gaf}. In terms of quark propagators, and with local sources, we can write
\begin{align}
 C_2^{\eta_c}(t,\bs{k})  &=   \langle  \sum_{\vec x }{\rm Tr}\left[ S_c^{\vec \theta}(0,0;\vec x,t)\gamma_5 S_{c^\prime} (\vec x,t;\vec 0,0) \gamma_5\right] \rangle\,,\cr
  C_2^{J/\psi}(t)  &=   \langle  \sum_{\vec x }{\rm Tr}\left[ S_c(0,0;\vec x,t)\gamma_k S_{c^\prime} (\vec x,t;\vec 0,0) \gamma_k \right] \rangle\,,
\end{align}
Instead of the local sources we use the smeared ones~\eqref{eq:smear_etac},
in order to suppress the couplings to the excited states. From Eq.~\eqref{eq:2pt_asympt}, and by using the time-reversal symmetry on the periodic lattice, we can then write
\begin{align}
\label{eq:effmass}
    \frac{C_2^{\eta_c}(t)}{C_2^{\eta_c}(t+1)} = \frac{\cosh[m^{\text{eff}}_{\eta_c}(t)(T/2-t)]}{\cosh[m^{\text{eff}}_{\eta_c}(t)(T/2 - t - 1)]}\,,
\end{align}
which defines the effective mass $m^{\text{eff}}_{\eta_c}(t)$, and similarly for $m^{\text{eff}}_{J/\psi}(t)$. Note that part of the statistical noise cancels in the difference of these effective masses, and
at large time separations one finds a plateau, the fit of which to a constant gives $\Delta = m_{J/\psi}- m_{\eta_c}$.
The plateaus obtained with the OS regularization are shown in Fig.~\ref{fig:A1}. 
%%%%%%%%%%%%%%%%%%%%
%%%%%%%%%%%%%%%%%%%%
The hyperfine splitting is evaluated at the central
values of the valence charm masses listed in
Table~\ref{tab:simudetails}. We determine its sensitivity
to the charm mass separately on each ensemble and for
each regularization, and use it to propagate the
uncertainties on $am_c$ into $\Delta$. The resulting
charm-mass tuning uncertainty is the dominant source
of error on ensemble A48 and is comparable to the
statistical uncertainty at fixed $am_c$ on the other
ensembles. Including this contribution in the quoted
uncertainties, we obtain the following results
(in MeV) for both regularizations on all ensembles:
\begin{equation}
\begin{aligned}
\label{eq:Dofa}
\Delta^\mathrm{TM}(a) =&138.3(6), 126.9(2),  \cr
& 121.2(3), 118.7(3), 118.6(4)\,,\cr
\Delta^\mathrm{OS}(a) =& 74.9(8), 85.8(2),  \cr
& 95.4(3), 103.0(3), 108.4(4)\,,
\end{aligned}
\end{equation}
ordered from the coarsest to the finest lattice of Table~\ref{tab:simudetails}.
As already mentioned, the results obtained with the two regularizations differ by $O(a^2)$ effects and should converge to a common continuum limit. We can therefore fit our data to
\begin{equation}
\begin{aligned}
\label{eq:cont}
\Delta^\mathrm{TM}(a) &= \Delta \, \left( 1 + A_2^\mathrm{TM}   a^2 + A_4^\mathrm{TM} a^4 \right)\,,\\
\Delta^\mathrm{OS}(a) &= \Delta \, \left( 1 + A_2^\mathrm{OS}   a^2 + A_4^\mathrm{OS} a^4 \right)\,. 
\end{aligned}
\end{equation}
We consider four fit variants by independently
including or omitting the $a^4$ term in each
regularization. The resulting continuum estimates
are combined using Bayesian model averaging with
BAIC weights~\cite{Neil:2022joj}.
The continuum extrapolation is illustrated in
Fig.~\ref{fig:3}, and our final result is
\begin{align}
\label{eq:hyp}
\Delta = m_{J/\psi} - m_{\eta_c} = 121.9(6)~\mathrm{MeV}\,.
\end{align} 
Since in the continuum extrapolation we clearly see the term proportional to $a^4$ for the TM 
regularization and not in the OS case, we give the values of $A_2$ and $A_4$ obtained from 
the fit of our data to Eq.~\eqref{eq:cont} in both regularization schemes:
\begin{equation}
\begin{aligned}
  A_2^\mathrm{TM}= -(24.7\pm 3.7)~\mathrm{fm}^{-2}, \quad& A_4^\mathrm{TM} = (4867\pm 379)~\mathrm{fm}^{-4},\\
  A_2^\mathrm{OS}= -(48.7\pm 3.6)~\mathrm{fm}^{-2}, \quad& A_4^\mathrm{OS} = (230\pm 414)~\mathrm{fm}^{-4}. 
\end{aligned}
\end{equation}
Note that our result in Eq.~\eqref{eq:hyp} agrees with conclusions made in previous lattice studies~\cite{Hatton:2020qhk,DeTar:2018uko,CLQCD:2024yyn,Yang:2014sea} in that we find a hyperfine splitting larger than the experimental one, $\Delta^\mathrm{exp} = 112.8(3)$~MeV~\cite{ParticleDataGroup:2026mpi}. Disconnected diagrams, omitted here, can contribute to this discrepancy. The pseudoscalar channel allows two-gluon annihilation, whereas the vector channel does not, and the disconnected contribution to $m_{J/\psi}$ starts at $O(\alpha_{s}^{3})$, due to the Landau-Yang theorem. For this reason, the disconnected contribution is expected to produce a larger shift to $m_{\eta_{c}}$ than to $m_{J/\psi}$. Assuming the difference between our result in Eq.~(\ref{eq:hyp}) and the experimental value of the hyperfine splitting to originate entirely from the missing disconnected contribution, we can estimate the effect of the latter as $\delta\Delta=-9.1(7)$~MeV. This difference is smaller than the error on $m_{\eta_c}=2980(14)$~MeV or on $m_{J/\psi}=3099(13)$~MeV. For that reason we prefer to stay neutral on that issue, as we cannot tell from our data whether the deviation comes from an underestimated $m_{\eta_c}$ or an overestimated $m_{J/\psi}$. Note also that the relative uncertainty of each of these quantities ($m_{\eta_c}$, $m_{J/\psi}$, $\Delta$) is about half a percent.~\footnote{It is worth mentioning the study of Ref.~\cite{Urrea-Nino:2025afu}, in which the authors attempted to estimate the effect of the disconnected diagrams through mixing with light quarkonia, and ended up with a shift of $\delta \Delta =39\,(24)$~MeV, which differs at the $2\sigma$ level from our (indirect) findings. Clearly, more research in this direction is needed.} 
%%%%%%%%%%%%%%%%%%%%
%%%%%%%%%%%%%%%%%%%%
\subsection{Form Factor}

The computational strategy to extract the form factor $\hat V(q^2)$ from our data was laid out in the previous section. As in the two-point analysis, we retain only the
quark-connected contribution to the three-point correlation
function in Eq.~\eqref{eq:2pts}. In terms of quark propagators and local sources, the three-point correlation
function of Eq.~\eqref{eq:2pts} reads
%%%%%%%%%%%%%%%%%%%%
\begin{figure}[b!]
\centering
\includegraphics[width=.98\linewidth]{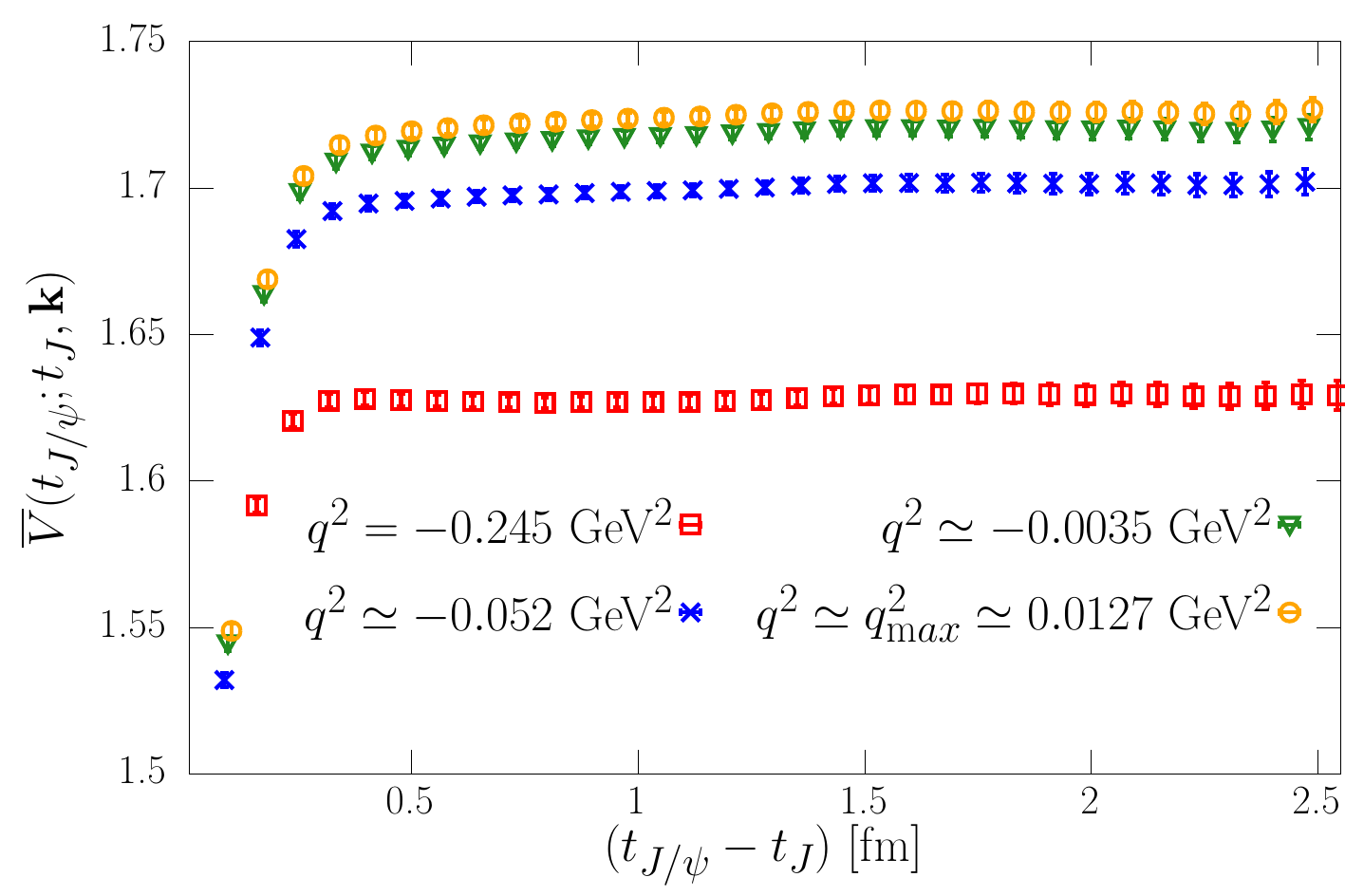}
\caption{\small 
The function of Eq.~\eqref{eq:11}, divided by the factor multiplying $\hat V(q^2)$ on its right-hand side. A fit to a constant on the plateau thus gives $\hat V(q^2)$.
Results for all the momentum injections are shown for the ensemble B64, cf. Table~\ref{tab:simudetails}.}
\label{fig:4} 
\end{figure}
%%%%%%%%%%%%%%%%%%%%

\begin{figure}[b!]
\centering
\includegraphics[width=\linewidth]{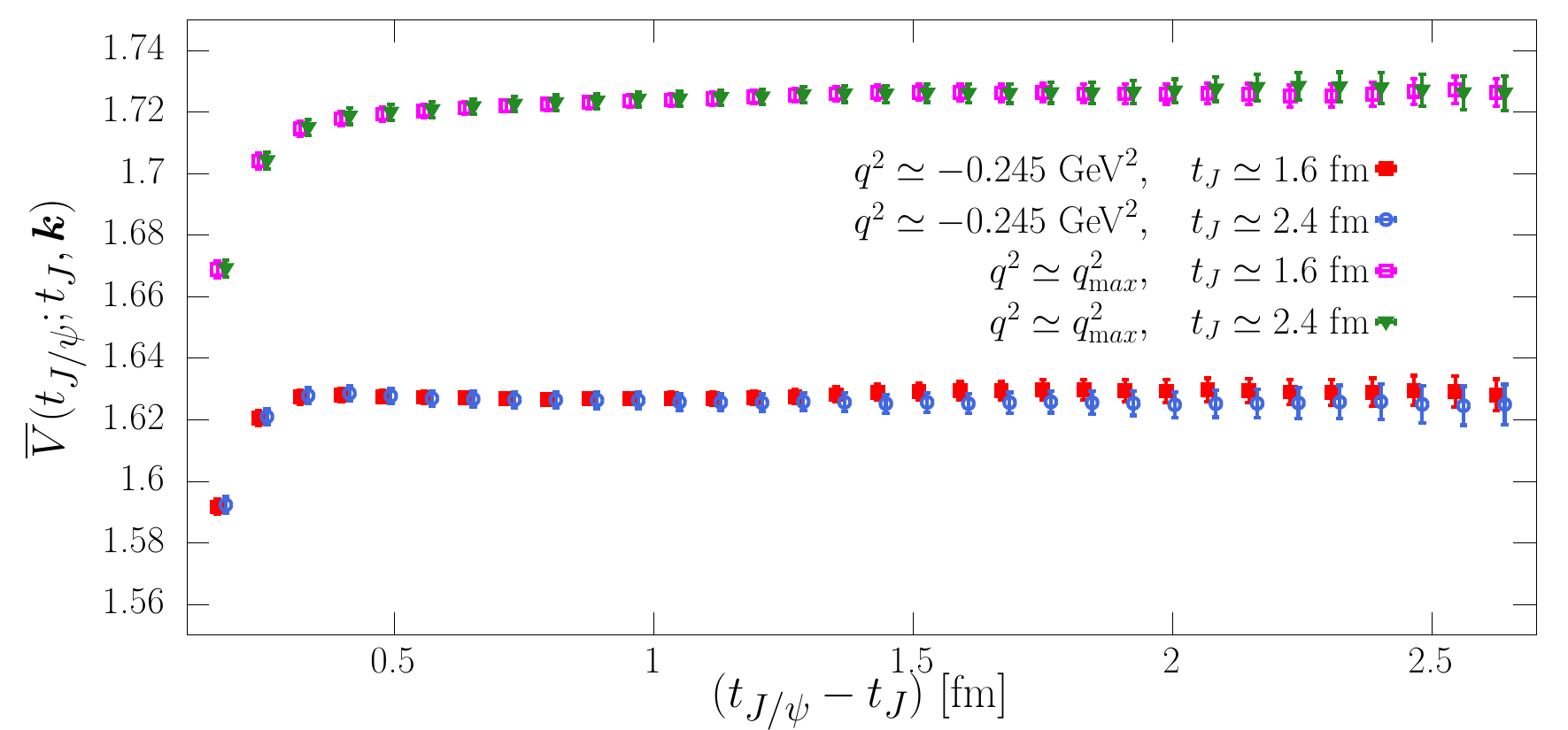}
\caption{\small 
Plateaus from which the form factor $\hat V(q^2)$ is extracted, for our smallest and largest momentum injections. The plot illustrates that the result is robust when $t_J=1.6$~fm, used to obtain the results of Table~\ref{tab:1_A}, is increased to $t_J=2.4$~fm. Illustration is provided for the ensemble B64. }
\label{fig:5} 
\end{figure}

\begin{table*}[t]
\renewcommand{\arraystretch}{1.6}
\centering
\begin{tabular*}{0.9\textwidth}{@{\extracolsep{\fill}}lcccc}
\toprule
Ens. 
& $q^2=-0.245~\mathrm{GeV}^2$ 
& $q^2=-0.052~\mathrm{GeV}^2$ 
& $q^2=-0.0035~\mathrm{GeV}^2$ 
& $q^2=0.0127~\mathrm{GeV}^2$ \\
\hline
A48  & 1.5621(25) & 1.6318(24) & 1.6501(25) & 1.6564(25) \\
B64  & 1.6292(29) & 1.7014(28) & 1.7201(27) & 1.7261(27) \\
C80  & 1.6749(15) & 1.7497(15) & 1.7692(15) & 1.7756(15) \\
D96  & 1.7051(22) & 1.7822(20) & 1.8023(20) & 1.8090(20) \\
E112 & 1.7187(38) & 1.7972(33) & 1.8183(32) & 1.8254(31) \\  \hline
continuum & 1.742(10) & 1.825(10) & 1.849(10) & 1.856(10) \\
\hline
\end{tabular*}
\caption{Form factor $\hat{V}(q^{2})$ on the five lattice ensembles of Table~\ref{tab:simudetails}, for the four values of $q^2$ corresponding to the $\eta_c$ three-momenta given in Eq.~\eqref{eq:moms}. The quoted $q^2$ values are obtained from Eq.~\eqref{eq:q2}
using the experimental $J/\psi$ and $\eta_c$ masses as input. The results extrapolated to the continuum limit are given in the last row. }
\label{tab:1_A}
\end{table*}
 \begin{align}
\label{eq:3pt_explicit1}
C_{\text{3}}^{ij}&(t_{\psi}; t_{J},\bs{k}) = \cr 
 & 2\, Z_V Q_{c}\sum_{\mathbf{x},\mathbf{y},\mathbf{z}} \langle \tr \left[ S_{c^\prime}(z, x) \gamma^5 S_{c}^{\theta}(x, y)  \gamma^{i}  S_{c}(y,z) \gamma^{j} \right] \rangle,\cr
\end{align}
where $Z_V(g_0^2)$ is the renormalization constant of the (local) electromagnetic current, computed in Ref.~\cite{ExtendedTwistedMass:2024nyi} and listed in Table~\ref{tab:RCS} (cf. Appendix~\ref{app:fetac}).
For this determination, we use the TM regularization,
$r_{c'}=-r_c$, for both the three-point functions and the
two-point functions entering their normalization.
 Note the factor $2$ in the above equation, which accounts for the photon being emitted either from the charm quark or from the antiquark.~\footnote{Together, these two contractions are consistent with the factor of four in the definition of the form factor, Eq.~\eqref{eq:FFV}.}
After implementing the smearing of the source operators and extracting the masses and couplings $Z_{J/\psi,\eta_c}$ from the fit to Eq.~\eqref{eq:2pt_asympt}, we combine them in the function of Eq.~\eqref{eq:C3tilde} and look for the plateau. For convenience we divide by the factor multiplying $\hat V(q^2)$ on the right-hand side of Eq.~\eqref{eq:11}, and show the resulting function $\overline V( t_\psi, t_J, k_z)$ in Fig.~\ref{fig:4} for all the momenta we consider, cf. Eq.~\eqref{eq:moms}. The plateaus are very pronounced, which is on the one hand the result of efficient smearing, and on the other hand due to the fact that the transition between the radially excited and the ground state is suppressed with respect to the one we are discussing here.~\footnote{
Taking the PDG values $\mathcal{B}(J/\psi \to \eta_c\gamma)=1.82(15)\%$ and $\mathcal{B}(\psi(2S) \to \eta_c\gamma)=0.36(5)\%$, together with $\Gamma_{J/\psi}=92.6(1.7)$~keV and
$\Gamma_{\psi (2S)}=286(16)$~keV, we get $|\hat V^\prime(0)/\hat V(0)| = 0.062(5)$, where $\hat V^\prime(0)$ is the form factor defined as
in Eq.~\eqref{eq:FFV}, but with $J/\psi \to \psi(2S)$.}
The results of the fits to a constant, for each momentum injection and each of our lattice ensembles, are given in Table~\ref{tab:1_A}.
We should emphasize that the results in Table~\ref{tab:1_A} have been obtained with $t_J=1.6$~fm. To check the robustness of our results, we repeated the whole computation on the ensemble B64 with $t_J$ increased to $2.4$~fm. The comparison is illustrated in Fig.~\ref{fig:5} for our smallest and largest momentum injections. Clearly, the plateaus obtained with the two values of $t_J$ are indistinguishable, indicating that $t_J=1.6$~fm is already sufficiently large to isolate the $\eta_c$ meson at the current level of precision, in agreement with our previous studies~\cite{Becirevic:2025ocx,Becirevic:2026gaf}. The form-factor results are obtained using the
central values of $am_c$ listed in
Table~\ref{tab:simudetails}. We assessed the sensitivity to the valence charm mass
by repeating the calculation on the B64 ensemble with a
$1\%$ change in $am_c$ with respect to the central value in Table~\ref{tab:simudetails}. The resulting changes in
$\hat V(q^2)$ are smaller than $0.05\%$.
Assuming a comparable relative sensitivity on the other
ensembles, the charm-mass uncertainties in
Table~\ref{tab:simudetails} imply estimated relative
uncertainties in $\hat V(q^2)$ below $0.02\%$ on
B64, C80, D96 and E112, and below $0.06\%$ on A48.
These estimates are small compared with the statistical
uncertainties in Table~\ref{tab:1_A}, indicating that
the uncertainty in the charm-quark mass has a negligible
impact on our determination of $\hat V(q^2)$ at the
present level of precision.
%%%%%%%%%%%%%%%%%%%%
%%%%%%%%%%%%%%%%%%%%
The spatial momenta in Eq.~\eqref{eq:moms} are fixed
to the same values in physical units on all ensembles.
We can therefore extrapolate the form factor to the
continuum separately at each momentum, without requiring
a combined fit in momentum and lattice spacing.
For each momentum, we fit the results of
Table~\ref{tab:1_A} to the ansatz
\begin{align}
\label{eq:V_cont}
\hat V(q^2,a) &=
\hat V^{\rm cont.}(q^2)
\left(1+v_2a^2+v_4a^4\right)\,.
\end{align}
We perform fits both linear in $a^2$,
obtained by setting $v_4=0$, and including the $a^4$
term. For each ansatz, we consider the full dataset
and the subset obtained by excluding the coarsest
ensemble, A48. At each momentum, the four continuum
estimates are combined using Bayesian model averaging
with BAIC weights~\cite{Neil:2022joj}.

\begin{figure}[b!]
\centering
\includegraphics[width=\linewidth]{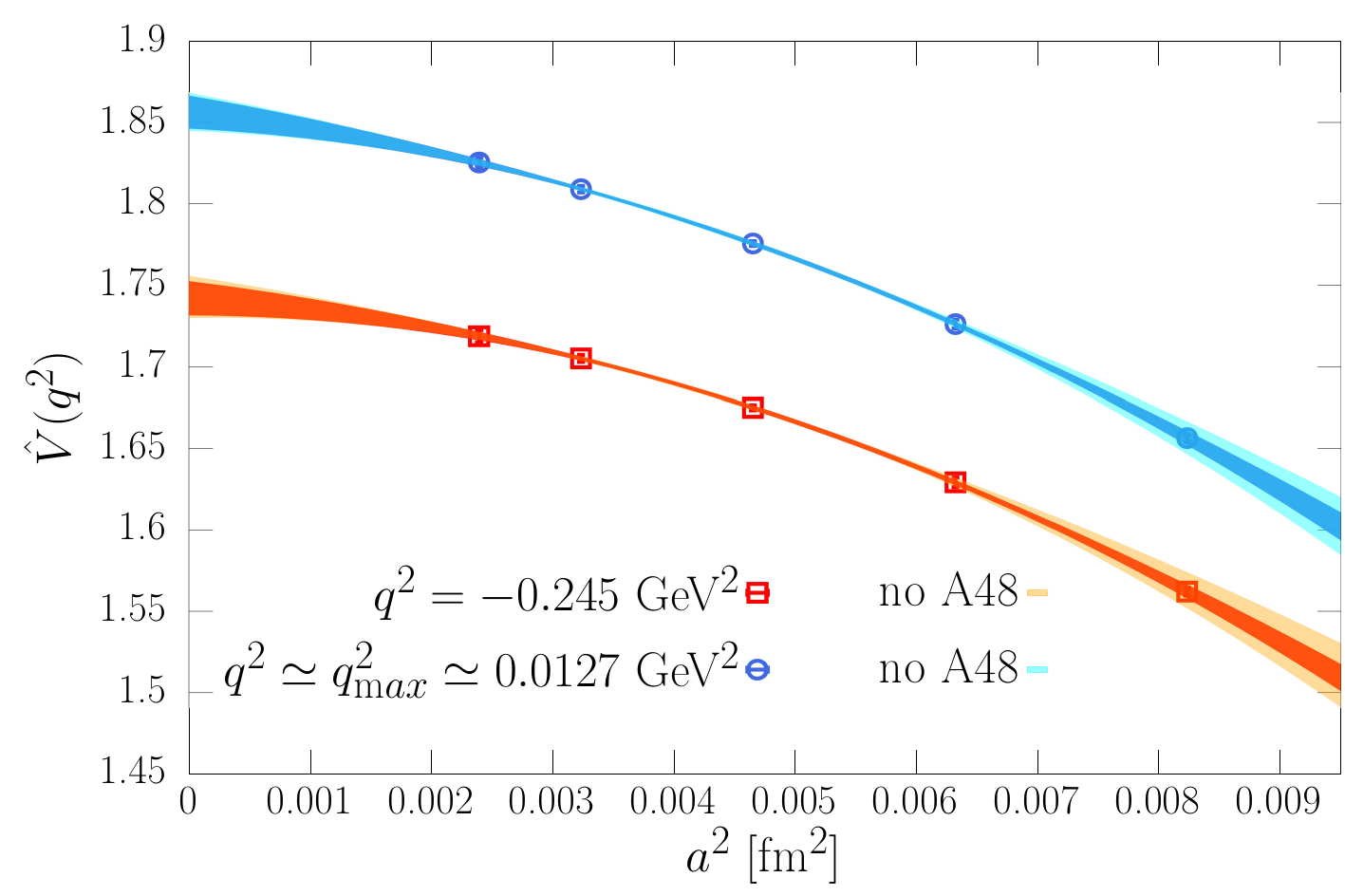}
\caption{\small 
Continuum extrapolation of the form factors obtained at finite lattice spacings. They should all approach the continuum limit as $a^2$, but our data clearly show a curvature, i.e. a term proportional to $a^4$. Illustration is provided for the smallest and the largest momentum injected to $\eta_c$.   }
\label{fig:6} 
\end{figure}

As illustrated in Fig.~\ref{fig:6}, the data exhibit
pronounced curvature as a function of $a^2$. The fits
linear in $a^2$ have large $\chi^2/\mathrm{dof}$ and
therefore have negligible BAIC weights, so that the final
estimates are dominated by the two fits including
the $a^4$ term. The resulting continuum values are
reported in Table~\ref{tab:1_A}.
 %%%%%%%%%%%%%%%%%%%%
%%%%%%%%%%%%%%%%%%%%

\begin{figure}[t!]
\centering
\includegraphics[width=\linewidth]{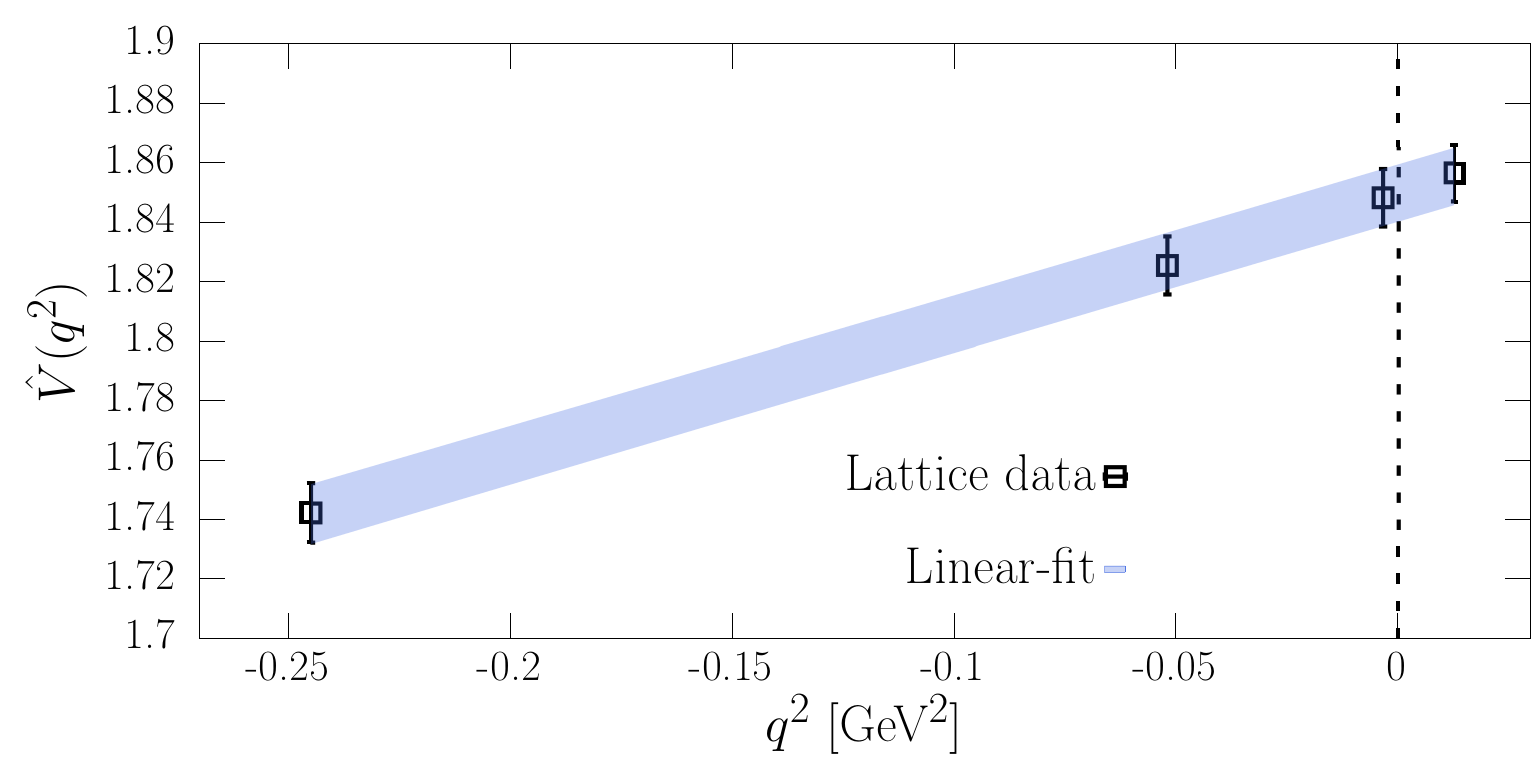}
\caption{\small 
$q^2$ behavior of the form factor $\hat V(q^2)$. Only the region to the right of the dashed vertical line is relevant to $J/\psi \to \eta_c e^+e^-$. 
The linear dependence extends deep into the region of negative $q^2$. 
 }
\label{fig:7} 
\end{figure}

Let us now describe the $q^2$ dependence of $\hat V(q^2)$ in the continuum limit. We observe a very clear linear dependence on $q^2$, as can be appreciated from Fig.~\ref{fig:7}, and from the fit of our data to 
\begin{align}
\label{eq:shape}
\hat V(q^2) = \hat V(0)\, \left( 1 + \alpha_V\, q^2\right)\,,
\end{align} 
we find 
\begin{align}
\label{eq:finalV0}
\hat{V}(0) = 1.850(10)\,,\quad \alpha_V = 0.238(9)~\mathrm{GeV}^{-2}\,,
\end{align} 
\noindent 
with a correlation between the two fit parameters of $\rho=-0.062$.
Compared with the previous results obtained with twisted mass QCD on the lattice, $\hat{V}(0) = 1.94(3)\left(^{+0}_{-4}\right)$~\cite{Becirevic:2012dc} and $\hat{V}(0) = 1.90(4)$~\cite{Meng:2024axn}, our result~\eqref{eq:finalV0} is somewhat lower. Note that, with respect to Ref.~\cite{Becirevic:2012dc}, in this study the $s$ and $c$ quarks are included in the QCD vacuum fluctuations. More importantly, in the current study
smaller lattice spacings are probed, and in particular the ensemble E112 helped us realize that the extrapolation to the continuum limit is not entirely linear in $a^2$, as was
suggested in Ref.~\cite{Becirevic:2012dc}. A small curvature bends the continuum extrapolation to a lower value. Furthermore, our result~\eqref{eq:finalV0} is obtained with a Wilson-type regularization of the quark action, and it fully agrees with $\hat{V}(0)=1.865(10)$, the value obtained from simulations with the staggered quark action in Ref.~\cite{Colquhoun:2023zbc}.~\footnote{Note also the earlier results obtained in the quenched approximation: on an anisotropic lattice with a single lattice spacing, $\hat V(0)=1.85(4)$ was obtained in Ref.~\cite{lattice-radiative-1}. That study was later extended to three lattice spacings, reaching the continuum limit with $\hat V(0)=1.93(4)$~\cite{Gui:2019dtm}.}  
 %%%%%%%%%%%%%%%%%%%%
%%%%%%%%%%%%%%%%%%%%
We recall that, as in other studies and in our previous papers on charmonia~\cite{Becirevic:2025ocx,Becirevic:2025idm,Becirevic:2026gaf}, we neglect the contribution of the disconnected diagrams.~\footnote{Including disconnected diagrams would also require a different methodology, such as the approach discussed in Ref.~\cite{Hansen:2019idp}.}

\section{Phenomenology \label{sec:pheno}}

\subsection{On-shell photon: $J/\psi \to \eta_c\gamma$}
We stay in the Standard Model and, using the definition~\eqref{eq:FFV}, write the width of the radiative decay to a real photon as 
\begin{align}
\label{eq:ppsi}
\Gamma(J/\psi\to\eta_{c}\gamma) = \alpha_\mathrm{em} Q_{c}^{2}\frac{16}{3}\frac{|\bs{k}|^{3}}{(m_{\eta_{c}}+m_{J/\psi})^{2}} |\hat{V}(0)|^{2}~,
\end{align}
with $|\bs{k}|$ given in Eq.~\eqref{eq:onshell_mom_Jpsi}, and $1/\alpha_\mathrm{em}=137.036$. With our $\hat{V}(0) = 1.850(10)$ we obtain 
\begin{equation}
\label{eq:rates2}
\begin{aligned}
&\Gamma(J/\psi\to\eta_{c}\gamma) \\
&\quad= 2.175(24)_{\hat V}(17)_{m_{\rm exp}}~\mathrm{keV} =  2.175(29)~\mathrm{keV}, \\
&\mathcal{B}(J/\psi\to\eta_{c}\gamma) = 2.35(5)\,\%\,,
\end{aligned}
\end{equation}
where for the last number we used the experimental $\Gamma(J/\psi)=(92.6\pm 1.7)$~keV~\cite{ParticleDataGroup:2026mpi}.
In the decay width, the first uncertainty comes from the form factor and the second from the (tiny) uncertainties of the masses of the two quarkonia;
the two are then combined in quadrature. As mentioned in the Introduction, the experimental situation regarding this branching fraction is unclear, see also Ref.~\cite{Schaaf:2026ivq}. Our result in Eq.~\eqref{eq:rates2} is $3.4\sigma$ larger than the value quoted by the PDG, $\mathcal{B}(J/\psi\to\eta_{c}\gamma)^\mathrm{exp} = 1.82(15)\,\%$, but it fully agrees with the recent combined BESIII estimate, $\mathcal{B}(J/\psi\to\eta_{c}\gamma)^\mathrm{exp} = 2.29(19)\,\%$~\cite{BESIII:2025vdn}.
It should also be noted that our result coincides with $\mathcal{B}(J/\psi \to \eta_c\gamma) = (2.35\pm 0.19)\%$, which we obtain by combining the BESIII result $\mathcal{B}(J/\psi \to \eta_c\gamma)\mathcal{B}(\eta_c\to \gamma\gamma)$ with the lattice QCD estimate $\mathcal{B}(\eta_c \to \gamma\gamma)= (2.23\pm 0.05)\times 10^{-4}$~\cite{Colquhoun:2023zbc}.~\footnote{We updated the result of Ref.~\cite{Colquhoun:2023zbc} using the latest $\Gamma(\eta_c)^\mathrm{exp}=30.0(5)$~MeV~\cite{ParticleDataGroup:2026mpi}.}  

\subsection{Off-shell photon: $J/\psi \to \eta_c\gamma^\ast$}
\begin{figure}[t!]
\centering
\includegraphics[width=\linewidth]{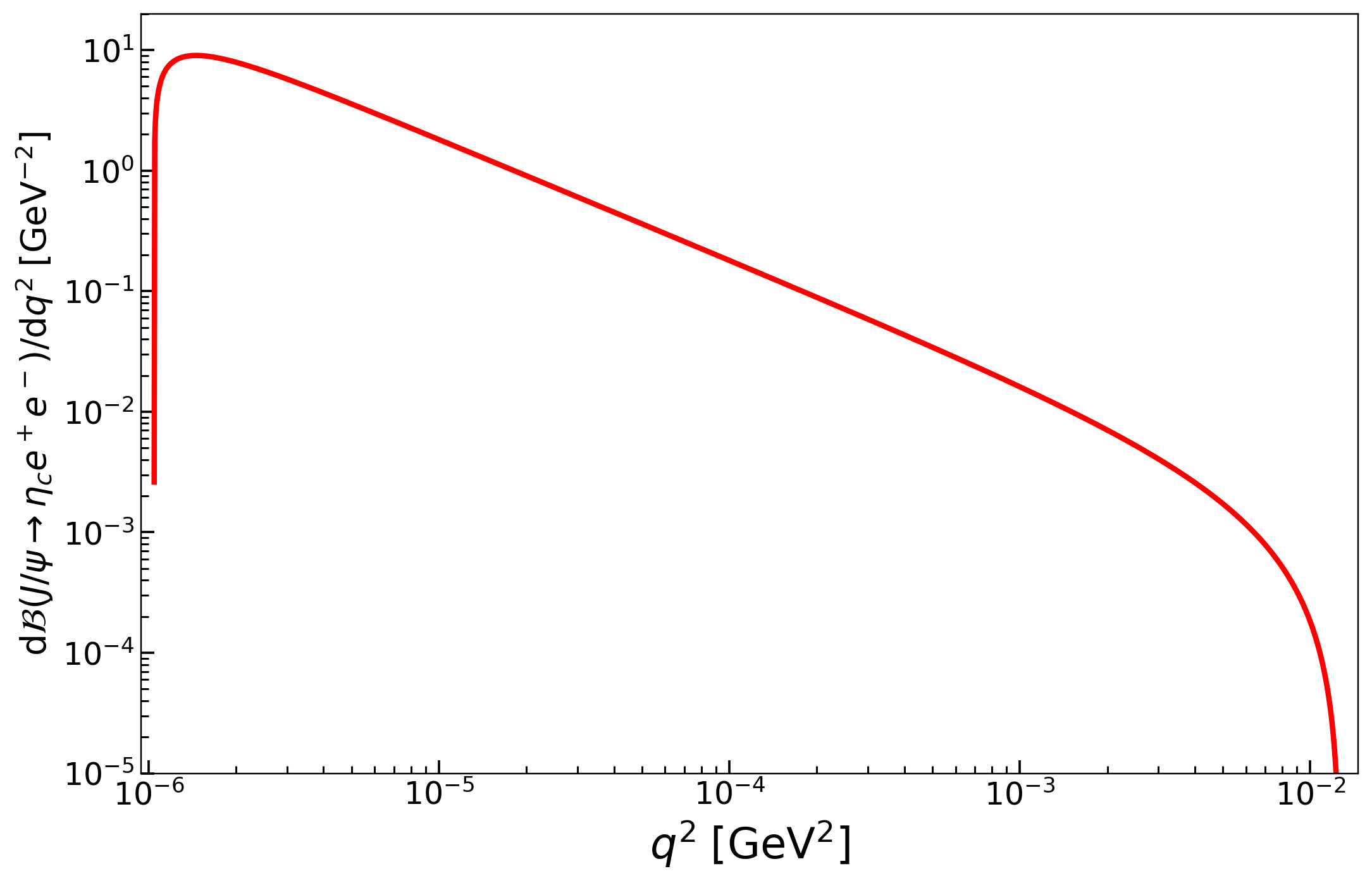}
\caption{\small
Differential branching fraction of the Dalitz decay, obtained from
Eq.~\eqref{eq:dalitz} with our results~\eqref{eq:finalV0} for the
form factor shape~\eqref{eq:shape}.}
\label{fig:8}
\end{figure}

In the Standard Model the so-called Dalitz decay,
$J/\psi\to\eta_c e^+e^-$, is mediated by the photon,
$J/\psi\to\eta_c\gamma^\ast\to\eta_c e^+e^-$.
The small available phase space suggests that the form factor
can be approximated by its value at $q^2=0$.
Our calculation allows us to quantify the accuracy of this approximation.
Its differential decay width reads:
\begin{equation}
\label{eq:dalitz}
\begin{aligned}
\frac{d\Gamma}{dq^2}
={}&
\frac{16\alpha^2 Q_c^2}
{9\pi(m_{J/\psi}+m_{\eta_c})^2q^2}
\,|\hat V(q^2)|^2
\\
&\times
\sqrt{1-\frac{4m_e^2}{q^2}}
\left(1+\frac{2m_e^2}{q^2}\right)
\frac{\lambda^{3/2}(m_{J/\psi}^2,m_{\eta_c}^2,q^2)}
{8m_{J/\psi}^3},
\end{aligned}
\end{equation}
where $\lambda(a^2,b^2,c^2)=[a^2-(b+c)^2]\,[a^2-(b-c)^2]$.
Using Eq.~\eqref{eq:shape} and our results~\eqref{eq:finalV0},
we obtain
\begin{equation}
\begin{aligned}
&\Gamma(J/\psi\to\eta_c e^+e^-)\\
&\quad=13.22(14)_{\hat V}(11)_{m_{\rm exp}}~\mathrm{eV},\\
&\mathcal{B}(J/\psi\to\eta_c e^+e^-)\\
&\quad=1.428(15)_{\hat V}(12)_{m_{\rm exp}}
  (26)_{\Gamma_{J/\psi}}\times10^{-4}.
\end{aligned}
\end{equation}
The first uncertainty comes from the lattice determination
of the form factor, including its normalization and slope, while
the second comes from the experimental uncertainties in the
$J/\psi$ and $\eta_c$ masses. For the branching fraction, the
third uncertainty is the experimental uncertainty on the total $J/\psi$ width.
The differential branching fraction is shown in Fig.~\ref{fig:8},
from which we see that most of the events lie at the lower end of
the $q^2$ spectrum.
%%%%%%%%%%%%%%%%%%%%
%%%%%%%%%%%%%%%%%%%%

The dependence on the form-factor shape can be isolated in the ratio
\begin{equation}
R=\frac{\mathcal{B}(J/\psi\to\eta_c e^+e^-)}
{\mathcal{B}(J/\psi\to\eta_c\gamma)}\,,
\end{equation}
in which both the normalization $\hat V(0)$ and the total
$J/\psi$ width cancel. At leading order in QED, we find
\begin{equation}
\label{eq:RR}
R=(6.078\pm0.004)\times10^{-3}\,,
\end{equation}
where the quoted uncertainty combines those of the slope
$\alpha_V$ and the experimental masses, and is dominated by the
uncertainty in the mass splitting $m_{J/\psi}-m_{\eta_c}$.
This agrees with $R^{\mathrm{exp}}=6.5(7)\times10^{-3}$~\cite{BESIII:2026gtl}.

To assess the constant-form-factor approximation, we repeat
the integration with $F(q^2)\equiv\hat V(q^2)/\hat V(0)=1$,
denoting the resulting ratio by $R_{\rm const}$. We obtain
\begin{equation*}
\frac{R-R_{\rm const}}{R_{\rm const}}
      =(0.0309\pm0.0012)\%\,.
\end{equation*}
Thus, the form-factor shape changes the integrated ratio by
only about $3\times 10^{-4}$ relative to the constant-form-factor
result. This quantifies why the latter approximation is adequate
at the present experimental precision. Over the physical interval,
$F(q^2)$ increases by only $0.30\%$; its still smaller effect on $R$
reflects the dominance of the low-$q^2$ region. \footnote{Note that in Ref.~\cite{BESIII:2026gtl} the experimentalists used $F(q^2)=\hat V(q^2)/\hat V(0) =1/( 1 - q^2/\Lambda^2)$ in their Monte Carlo simulation, varying $\Lambda \in (3.686,3.773)$~GeV, as suggested in Ref.~\cite{Gu:2019qwo}. From our lattice QCD study, however, we obtain a smaller value,
$\Lambda\simeq 1/\sqrt{\alpha_V} = 2.05(4)$~GeV.}

\begin{figure}[t!]
\centering
\includegraphics[width=\linewidth]{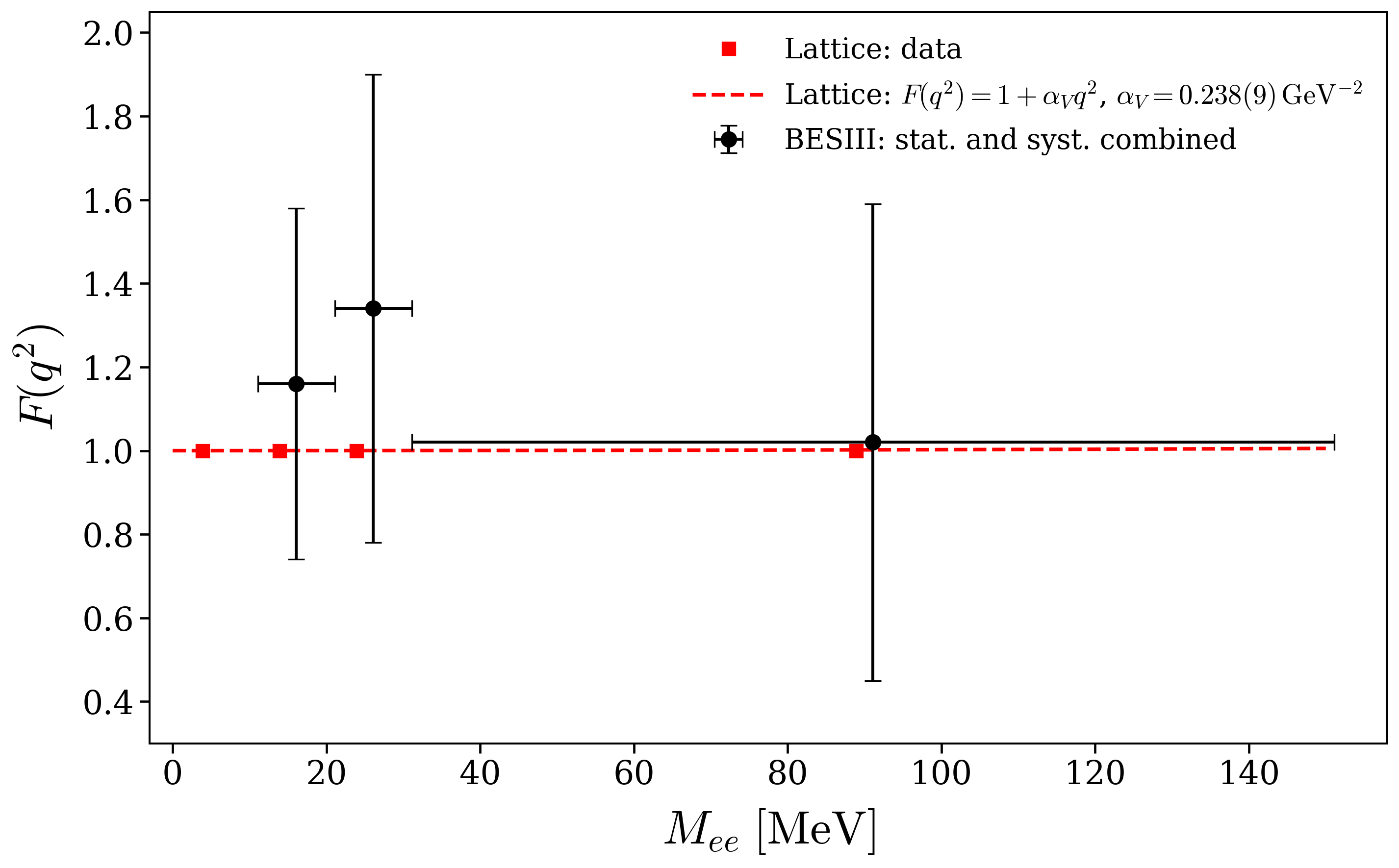}
\caption{\small
Experimental results for the shape of the form factor,
$F(q^2)=\hat V(q^2)/\hat V(0)$, extracted in four bins of
$M_{ee}=\sqrt{q^2}$ (cf. Ref.~\cite{BESIII:2026gtl}), compared
with our lattice results. The experimental data are slightly
offset to the right for easier comparison.}
\label{fig:9}
\end{figure}

For the differential shape, Fig.~\ref{fig:9} compares our
prediction for the normalized form factor $F(q^2)$ with the
BESIII extraction~\cite{BESIII:2026gtl}, using their four bins
in $M_{ee}\equiv\sqrt{q^2}$:
$(0,10)$, $(10,20)$, $(20,30)$, and $(30,150)$~MeV.\footnote{The last bin extends beyond the
on-shell kinematic endpoint
$\sqrt{q^2_{\rm max}}=\Delta=112.8(3)$~MeV. This is an experimental
choice, meant to capture events that may arise from the width
of the $\eta_c$.}

 Before closing this discussion, we must add that our result~\eqref{eq:RR} does not include the QED radiative corrections. To get an idea of the size of such corrections, we refer to Ref.~\cite{Husek:2015sma}, in which it was shown that the NLO QED correction increases the analogous ratio for $\pi^0$ decays by $0.8\%$. 
%%%%%%%%%%%%%%%%%%%%
%%%%%%%%%%%%%%%%%%%%

%%%%%%%%%%%%%%%%%%%%%%%%%%%%%%%%%%%%%%%%
\subsection{Impact of $\eta_c$ on $\mathcal{B}(J/\psi \to \gamma + \mathrm{invisible})$}\label{ssec:dec cst}
%%%%%%%%%%%%%%%%%%%%%%%%%%%%%%%%%%%%%%%%
It was recently argued in Ref.~\cite{Meng:2026ckc} that the hadronic contribution
to $J/\psi \to \gamma + \mathrm{invisible}$ in the Standard Model can be computed on the lattice.
To that end, the authors consider $J/\psi \to \nu\bar{\nu} \gamma$, which involves the hadronic tensor 
\begin{equation}
\label{eq:HT}
\begin{aligned}
H^{\mu\nu}(q,p) &= \int d^{4}x \, e^{iqx} \,\langle0|\mathcal{T}\left[  J_{\rm em}^{\mu}(x) J_{Z}^{\nu}(0)\right] |J/\psi(p,\epsilon)\rangle \\
& = \varepsilon^{\mu\nu\alpha\beta} \epsilon_{\alpha}q_{\beta} \, F_1 + (\epsilon \cdot q ) 
\varepsilon^{\mu\nu\alpha\beta} q_{\alpha}p_{\beta} \, F_2\\
&+ \varepsilon^{\mu\rho\alpha\beta} \epsilon_{\rho}q_{\alpha} p_{\beta} k^\nu F_3  +
q^{\mu} \varepsilon^{\nu\rho\alpha\beta} \epsilon_{\rho}q_{\alpha} p_{\beta} F_4  \,.
\end{aligned}
\end{equation}
Here we wrote the most general decomposition in terms of the hadronic form factors
$F_{1-4}\equiv F_{1-4}(k^2)$. Note that for the decay to a real photon, for which the above decomposition is appropriate, the contribution of $F_4$ vanishes identically,
and it can be dropped from the discussion. If one considers a virtual photon case, as in the Dalitz-type decay $J/\psi \to \ell^+\ell^- \bar\nu \nu$, 
 the decomposition has to be redone.  In the above expression $p$ and $q$ are the four-momenta of $J/\psi$ and of the photon,
$\epsilon$ is the $J/\psi$ polarization, $k=p-q$,
and in the $J/\psi$ rest frame $k^{2}$ is related to the photon energy $\omega = |\bs{k}|$ via 
\begin{align}
k^{2} = m_{J/\psi}^{2} -2m_{J/\psi} \omega~.  
\end{align}
The current coupling the fermions $f$ to the $Z$ boson reads 
\begin{equation}
J_{Z}^{\nu} = \sum_{f} \bar{f}\gamma^{\nu}( g_{V}^{f} - g_{A}^{f}\gamma^{5})f~,
\end{equation}
where $g_{V}^{f} = T_{3}^{f} - 2Q_{f}\sin^{2}\theta_{W}$, $g_A^f= T_{3}^{f}$. 
Using the above decomposition, one finds the decay rate 
\begin{equation}
\label{eq:GammaPsi2}
\begin{aligned}
\Gamma(&J/\psi\to \nu\bar{\nu} \gamma) =\frac{\alpha G_F^2}{6\pi^2 m_{J/\psi}}\int\limits_{0}^{\frac{1}{2}m_{J/\psi}} \!d\omega\;\omega^3 \\
&
\times \Big[(m_{J/\psi}^2-2m_{J/\psi} \omega )\,|F_1-m_{J/\psi}\omega F_2|^2+m_{J/\psi}^2|F_1|^2\Big].
\end{aligned}
\end{equation}
This expression reduces to the rate given in Ref.~\cite{Meng:2026ckc} only if we take $F_2=0$. 
Since the pseudoscalar and axial $c\bar c$ states are heavier than $J/\psi$, the form factors $F_{1-3}$ can be computed on the lattice
by means of the spectral-function method. The obvious exception is $\eta_c$, which is lighter, can be on shell, and therefore contributes as a pole.
In this paper we do not compute $F_{1-3}$; instead, we point out the pole contribution, which has not been discussed in the literature. We have
\begin{equation}
\begin{aligned}
&F_3\supset\frac{R_{\eta_{c}}}{k^2-m_{\eta_c}^2+im_{\eta_c}\Gamma_{\eta_c}},\quad 
&|R_{\eta_{c}}|=\frac{4g_A^cQ_cf_{\eta_c}\hat V(0)}{m_{J/\psi}+m_{\eta_c}}\,,
\end{aligned}
\end{equation}
where the residue $R_{\eta_{c}}$ is expressed in terms of quantities discussed in this paper. The only missing ingredient
is $f_{\eta_c}$, which parametrizes the hadronic matrix element of the axial current,
\begin{align}
\label{eq:fetac}
    \langle 0|\bar{c} \gamma_\mu \gamma_5 c |\eta_c(p) \rangle &= i f_{\eta_c}p_\mu \,,
\end{align}
and which we computed on the same gauge field configurations, with both regularizations (TM and OS).
After extrapolation to the continuum limit we obtain
\begin{equation}
\label{eq:RESfetac}
f_{\eta_c} = (397.1\pm 3.5)~\mathrm{MeV} \,.
\end{equation}
More details can be found in Appendix~\ref{app:fetac}.
In the narrow-width approximation we have
\begin{equation}
|k^2F_3|^2\, \to\, {\pi\over  m_{\eta_c} \Gamma_{\eta_c}} m_{\eta_c}^4|R_{\eta_{c}}|^2\,\delta(k^2-m_{\eta_c}^2)\,,
\end{equation}
so that
\begin{equation}
\begin{aligned}
&\Gamma^{\rm pole}(J/\psi\to f\bar f \gamma) =\Gamma(J/\psi\to\eta_c\gamma)\,\frac{\Gamma(\eta_c\to f\bar f)}{\Gamma_{\eta_c}},\\
&\Gamma(\eta_c\to f\bar f)=\frac{G_F^2(g_A^c)^2(g_A^f)^2}{\pi}f_{\eta_c}^2\,m_f^2\,m_{\eta_c}\,\sqrt{1-\frac{4m_f^2}{m_{\eta_c}^2}},
\end{aligned}
\end{equation}
while $\Gamma(J/\psi\to\eta_c\gamma)$ is given in Eq.~\eqref{eq:ppsi}.
In the above expressions we took the neutral fermion $f$ to be massive.
While this contribution is absent in the Standard Model for $f=\nu$, in the limit of vanishing neutrino masses, it can be significant in scenarios with massive (sterile) neutrinos 
or dark fermions with an axial coupling. In these scenarios the $\eta_c$ pole contributes with a $1/\Gamma_{\eta_c}$ enhancement, multiplied by a helicity factor proportional
to $m_f^2/m_{\eta_c}^2$.

Since experimental limits on this process exist~\cite{BESIII:2020sdo}, a general expression for the decay rate to massive neutral fermions, $J/\psi \to f\bar f \gamma$,
can be of interest for the phenomenology of sterile neutrinos~\cite{Bondarenko:2018ptm} or of dark matter particles~\cite{Li:2021phq,Fernandez:2014eja,Fernandez:2015klv,Calibbi:2022ddo}.
It reads  
\begin{equation}
\begin{aligned}
\Gamma={}&\frac{N_f\,\alpha G_F^2}{9\pi^2m_{J/\psi}}\int\limits_0^{\omega_{\max}}\!d\omega\;\omega^3\beta\\
&\times\Big\{ (g_A^f)^2\,\frac{6m_f^2m_{J/\psi}^2}{k^2}\,\big|F_1+k^2F_3\big|^2\\
&+\Big[(g_V^f)^2\Big(1+\frac{2m_f^2}{k^2}\Big)+(g_A^f)^2\beta^2\Big]\\
&\times\Big(k^2|F_1-m_{J/\psi}\omega F_2|^2+m_{J/\psi}^2|F_1|^2\Big)\Big\},
\end{aligned}
\end{equation}
where $N_f$ is the number of neutral fermion species, $\beta =\sqrt{1-4m_f^2/k^2}$, and $\omega \leq \omega_\mathrm{max}=(m_{J/\psi}^2 - 4 m_f^2)/(2 m_{J/\psi})$. Obviously, in scenarios beyond the Standard Model the couplings $G_F\, g_{V,A}^f$ should be replaced by those of the particular model. Note that the pole term emphasized here was not included in Refs.~\cite{Li:2021phq,Fernandez:2014eja,Fernandez:2015klv,Calibbi:2022ddo}.
As before, in the above discussion we ignored the disconnected diagrams. Including them would also bring in the light states with axial couplings, such as $\eta$ and $\eta^\prime$, the light axial-vector states, and their excitations.

%%%%%%%%%%%%%%%%%%%%%%%%%%%%%%%%%%%%%%%%
\section{Summary}\label{sec:summary}
%%%%%%%%%%%%%%%%%%%%%%%%%%%%%%%%%%%%%%%%

In this paper we computed the form factor relevant to the radiative decay between the two lightest charmonia, $J/\psi \to \eta_c\gamma$, by means of numerical simulations of QCD on the lattice. Relative to Ref.~\cite{Becirevic:2012dc}, this
calculation includes $N_\mathrm{f}=2+1+1$ dynamical
quark flavors and uses five lattice spacings, extending
down to $a\simeq 0.049~{\rm fm}$.
The gauge ensembles were generated by the ETM
Collaboration using the Wilson-Clover twisted mass
action at maximal twist, so that the leading cutoff
effects in the observables considered here are of
order $a^2$. The finer lattice spacings allow us to
resolve curvature in the $a^2$ dependence of the form
factor, demonstrating the need to include an $a^4$
term in the continuum extrapolation.

Our final result for the form factor, $\hat V(0)$ in Eq.~\eqref{eq:finalV0}, leads to the decay rate~\eqref{eq:rates2}, which is larger than the PDG average~\cite{ParticleDataGroup:2026mpi} but in good agreement with the recent BESIII value~\cite{BESIII:2025vdn}. We reiterate that the experimental situation regarding this decay mode should be clarified. Among the other lattice QCD determinations, we emphasize the very good agreement with the result of an extensive computation of the same form factor with the staggered quark action~\cite{Colquhoun:2023zbc}.

In addition to the on-shell photon case, we also computed
the form factor for an off-shell photon, needed for
$J/\psi \to \eta_c e^+e^-$, whose decay rate has recently
been measured by BESIII~\cite{BESIII:2026gtl}.
Our prediction agrees with the experimental result and
has a substantially smaller uncertainty.
Over the range studied, the form factor is well
described by a linear dependence on $q^2$.
Our determination of its slope, cf. Eq.~\eqref{eq:finalV0},
shows that this dependence increases the integrated
Dalitz-to-radiative ratio by only about $0.03\%$,
quantifying the accuracy of the constant-form-factor
approximation for this observable.

We also determine the quark-connected contribution
to the hyperfine splitting, obtaining
$\Delta=121.9(6)$~MeV.
In perturbative QCD, the omitted disconnected
contributions start at $O(\alpha_s^2)$ in the
pseudoscalar channel through two-gluon annihilation,
and at $O(\alpha_s^3)$ in the vector channel through
three-gluon annihilation.
Their effects on the two masses are therefore not
expected to cancel, and the resulting correction can
be significant relative to the quark-connected
contribution to the hyperfine splitting.
Comparison with experiment gives
$\Delta^\mathrm{exp}-\Delta=-9.1(7)$~MeV.
Assuming the Standard Model and neglecting
electromagnetic corrections, this difference implies
an indirect estimate of approximately $-9$~MeV for
the disconnected contribution to the hyperfine
splitting. Its sign is opposite to that of the
central value obtained in the recent direct lattice
study of Ref.~\cite{Urrea-Nino:2025afu}, motivating
further investigation of these contributions.

Finally, we commented on the hadronic contributions to the $J/\psi \to \nu\bar \nu \gamma$ decay rate, recently discussed in Ref.~\cite{Meng:2026ckc}.
We provided the expressions based on the general decomposition of the hadronic tensor, and discussed the $\eta_c$-pole contribution to one of the form factors. That contribution becomes important in
$J/\psi \to f\bar f \gamma$, where $f$ is a massive neutral fermion, and can therefore be of interest for the phenomenology of sterile neutrinos or dark matter fermions.
To compute the $\eta_c$-pole contribution, besides the form factor discussed above, we also needed the decay constant $f_{\eta_c}$. Our new result, given in Eq.~\eqref{eq:RESfetac}, agrees with the values obtained in two other extensive lattice QCD studies~\cite{Hatton:2020qhk,CLQCD:2024yyn}. 

\section*{Acknowledgments}

\label{sec:akno}
We thank Yijia Zeng from BESIII for correspondence and clarifications regarding Ref.~\cite{BESIII:2026gtl}. We thank the ETMC for a most enjoyable collaboration. V.L., G.G., R.F., and N.T. have been supported by the Italian Ministry
of University and Research (MUR) and the European Union (EU) – Next Generation EU, Mission 4, Component 1, PRIN 2022, CUP F53D23001480006. 
F.S. is supported by ICSC – Centro Nazionale di Ricerca in High Performance Computing, Big Data and Quantum Computing, funded by European Union - Next Generation EU and by Italian  Ministry of University and Research (MUR) project FIS\_00001556. We acknowledge support from the LQCD123, ENP, and SPIF Scientific Initiatives of the Italian Nuclear Physics Institute (INFN). 
This project has received support from the IN2P3 (CNRS) Master Project HighPTflavor. D.B. thanks Kavli-IPMU for hospitality and funding from the EU’s Horizon Europe research and innovation
programme under the Marie Sklodowska-Curie Staff Exchange grant agreement No. 101086085 – ASYMMETRY.

The open-source packages tmLQCD~\cite{Jansen:2009xp,Abdel-Rehim:2013wba,Deuzeman:2013xaa,Kostrzewa:2022hsv}, LEMON~\cite{Deuzeman:2011wz}, DD-$\alpha$AMG~\cite{Frommer:2013fsa,Alexandrou:2016izb,Bacchio:2017pcp,Alexandrou:2018wiv}, QPhiX~\cite{Schrock:2015gik} and QUDA~\cite{Clark:2009wm,Babich:2011np,Clark:2016rdz} have been used in the ensemble generation.

We gratefully acknowledge the ICSC - Centro Nazionale di Ricerca in High Performance Computing for providing computing time under the allocations RAC 1916318. We gratefully acknowledge CINECA for the provision of GPU time on Leonardo supercomputing facilities under the specific initiative INFN-LQCD123, and under project IscrB VITO-QCD, project IscrB SemBD, project IscrB ADSL2 and project IscrB Hcee. We gratefully acknowledge EuroHPC Joint Undertaking for awarding us access to MareNostrum5 through the project EHPC-EXT-2024E01-031. The authors gratefully acknowledge the Gauss Centre for Supercomputing e.V. (www.gauss-centre.eu) for funding this project by providing computing time on the GCS Supercomputers SuperMUC-NG at Leibniz Supercomputing Centre. The authors acknowledge the Texas Advanced Computing Center (TACC) at The University of Texas at Austin for providing HPC resources (Project ID PHY21001). We acknowledge EuroHPC Joint Undertaking for awarding the project ID EHPC-EXT-2023E02-052 access to MareNostrum5 hosted at the Barcelona Supercomputing Center, Spain. We also thank GENCI for granting us access to the Jean Zay computers of the computing center IDRIS in Orsay.

\newpage
\appendix

%%%%%%%%%%%%%%%%%%%%%%%%%%%%%%%%%%%%%%%%
\section{Lattice QCD determination of $f_{\eta_c}$}\label{app:fetac}
%%%%%%%%%%%%%%%%%%%%%%%%%%%%%%%%%%%%%%%%
In this appendix we briefly discuss the determination
of $f_{\eta_c}$, the decay constant parametrizing the
nonperturbative QCD effects in the matrix element
of Eq.~\eqref{eq:fetac}.
As in the rest of this work, we retain only
quark-connected contractions. These can be represented
using the mass-degenerate valence charm fields $c$
and $c'$, with off-diagonal bilinears
$\bar c\Gamma c'$.
The corresponding renormalized operators obey the
nonsinglet axial Ward identity in the continuum,
\begin{align}
\label{eq:AWS}
\partial_\mu
\left(\bar c\gamma^\mu\gamma_5 c'\right)^R
=
2m_c^R\left(\bar c i\gamma_5 c'\right)^R\,.
\end{align}
This identity allows the connected-part of the decay constant
to be determined from either the axial-current
or the pseudoscalar matrix element.
We denote the corresponding lattice determinations
by $f_{\eta_c}$ and $\bar f_{\eta_c}$, respectively.
At finite lattice spacing they can differ by cutoff
effects, but they must approach the same continuum
limit. Throughout this appendix, the notation
$\eta_c$ refers to the pseudoscalar state obtained
from the connected correlators.

We consider the two bare local operators
\begin{align*}
A_0^{\rm bare} &= \bar c\gamma_0\gamma_5 c'\,,\\
P^{\rm bare} &= 2m_c\bar c\gamma_5 c'\,,
\end{align*}
where $m_c$ is the bare charm-quark mass.
For either choice
$\hat O_{\eta_c}\in\{A_0^{\rm bare},P^{\rm bare}\}$,
we define the zero-momentum Euclidean two-point
correlation function
\begin{align}
\label{eq:corrX}
C^{\eta_c}_{2,\hat O}(t)
&\equiv
\sum_{\mathbf{x}}
\left\langle
\hat O_{\eta_c}(\mathbf{x},t)
\hat O_{\eta_c}^{\dagger}(\mathbf{0},0)
\right\rangle\,.
\end{align}
Here $t$ is the Euclidean separation between the
source and the sink, and the spatial sum projects
onto states with vanishing momentum.
For sufficiently large $t$ and $T-t$, the correlator
is dominated by the $\eta_c$ ground state,
\begin{align*}
C^{\eta_c}_{2,\hat O}(t)
&=
\frac{|Z_{\hat O}^{\eta_c}|^2}{2m_{\eta_c}}
\left[
e^{-m_{\eta_c}t}
+e^{-m_{\eta_c}(T-t)}
\right]
+\ldots\,,
\end{align*}
where $T$ is the temporal extent of the lattice,
the ellipsis denotes excited-state contributions,
and
\begin{align}
Z_{\hat O}^{\eta_c}
=
\langle0|\hat O_{\eta_c}|\eta_c(\mathbf{0})\rangle
\end{align}
is the overlap of the chosen local operator with
the ground state.

The renormalized operators are
$A_0^R=Z_{\rm reg}A_0^{\rm bare}$ and
$P^R=\overline Z_{\rm reg}P^{\rm bare}$,
with matrix elements
\begin{equation}
\label{eq:renormalized_decay_matrix_elements}
\begin{aligned}
\langle0|A_0^R|\eta_c(\mathbf{0})\rangle
&=f_{\eta_c}m_{\eta_c}\,,\\
\langle0|P^R|\eta_c(\mathbf{0})\rangle
&=\bar f_{\eta_c}m_{\eta_c}^2\,.
\end{aligned}
\end{equation}
The regularization-dependent renormalization factors
$Z_{\rm reg}$ and $\overline Z_{\rm reg}$ are specified
below.

As discussed in Sec.~\ref{sec:definitions}, spatially
smeared interpolating operators improve the overlap
with the ground state. In the numerical analysis,
we use smeared-smeared and local-smeared two-point
correlators, constructed as in Eq.~\eqref{eq:2pts}.
In a smeared-smeared correlator, the interpolating
operators at both the source and the sink are
smeared. In a local-smeared correlator, the source
is smeared while the sink is the local operator
$A_0^{\rm bare}$ or $P^{\rm bare}$.

\begin{figure}[t!]
\centering
\includegraphics[width=.98\linewidth]{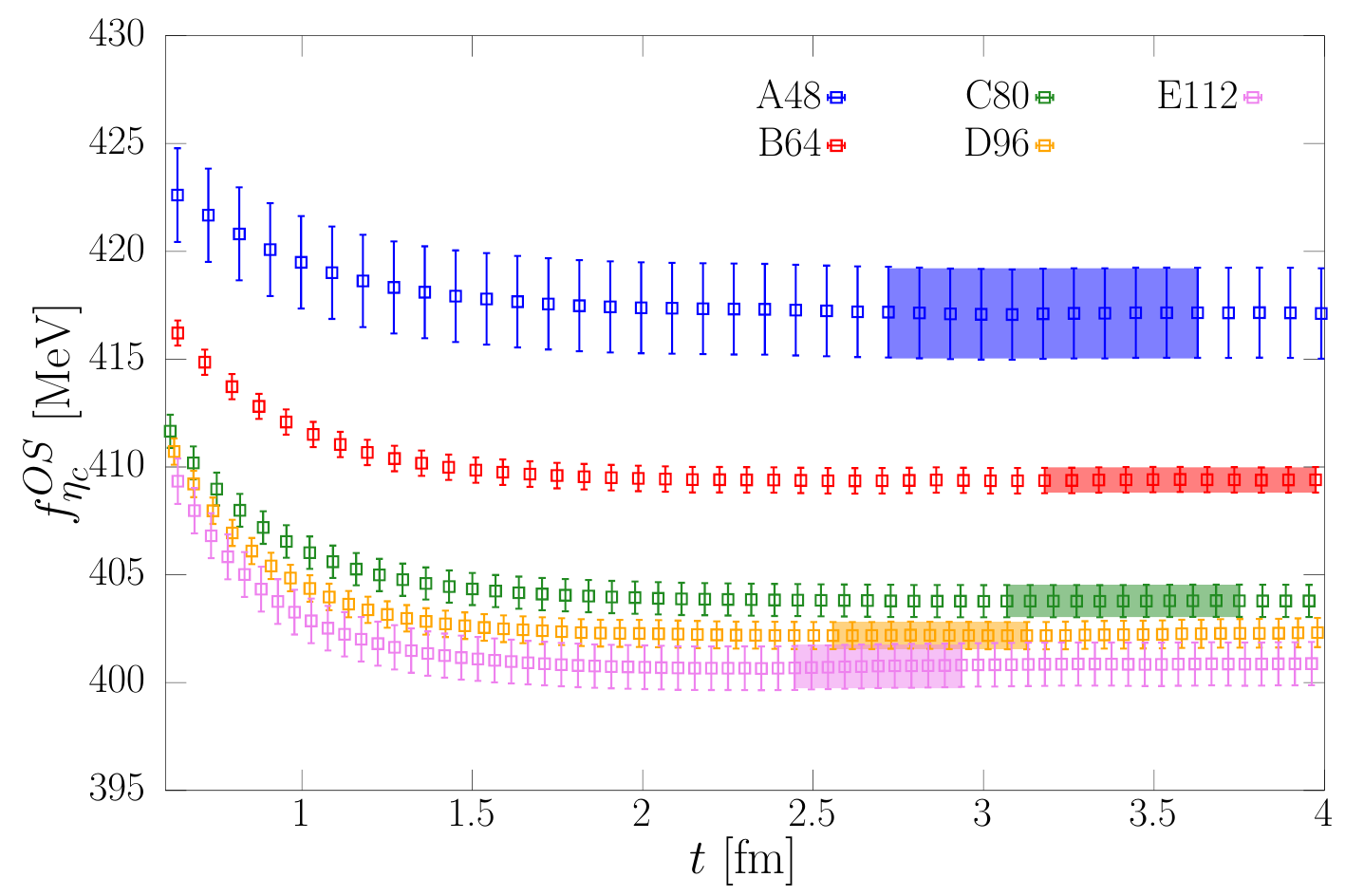}\\
\includegraphics[width=.98\linewidth]{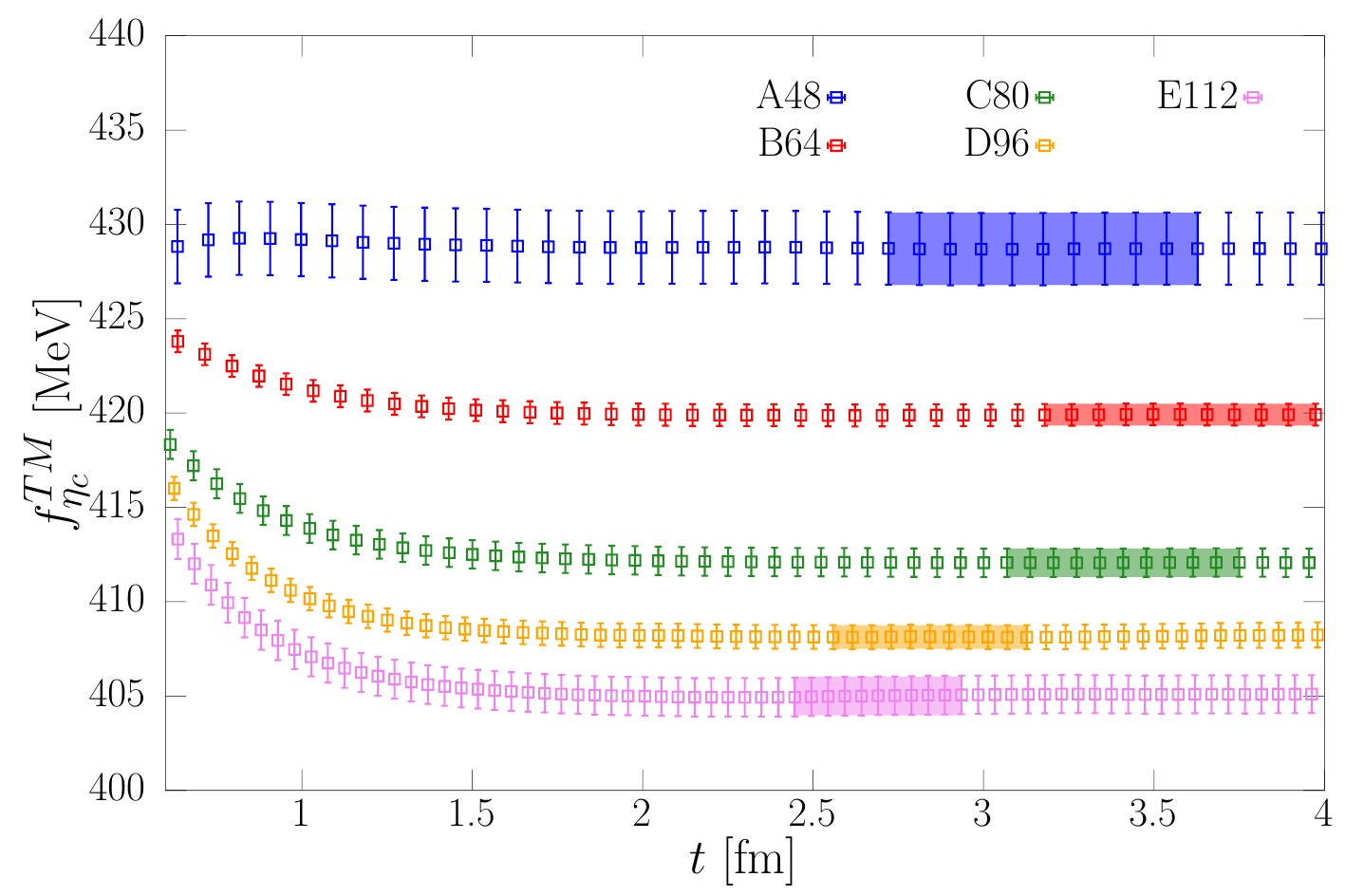}
\caption{\small 
Decay constant $f_{\eta_c}$ with the OS (upper panel) and TM (lower panel) regularization, obtained from a fit to a constant in the highlighted regions, for each of the lattices used in this work. }
\label{fig:1} 
\end{figure}

Writing the overlap of the smeared interpolator as
$Z_S^{\eta_c}$, the coefficients of the
forward-propagating ground-state contribution are
$|Z_S^{\eta_c}|^2/(2m_{\eta_c})$ and
$Z_{\hat O}^{\eta_c}(Z_S^{\eta_c})^*/(2m_{\eta_c})$
for the smeared-smeared and local-smeared correlators,
respectively. Combining these correlators therefore
allows us to determine the bare local matrix
elements needed for the decay constants.
As before, for the valence quarks we use either the TM or the OS regularization, which amounts to using $\bar c\gamma_0 \gamma_5 c^\prime$ for the axial current with $r_c= - r_{c^\prime}$ or $r_c= r_{c^\prime}$, respectively, $r_{c^{(\prime)}}$ being the parameter in the action~\eqref{eq:tm_action}. The same rule applies to the pseudoscalar density. For the TM case $Z_{\mathrm{reg}} = Z_V$ and $\overline Z_{\mathrm{reg}} = 1$, whereas for the OS case $Z_{\mathrm{reg}} = Z_A$ and $\overline Z_{\mathrm{reg}} = (Z_P/Z_S)^{-1}$. The renormalization constants $Z_{V},Z_{A}$, and $Z_{P}/Z_{S}$ are obtained from Ward identities and the universality of
renormalized matrix elements, and their values for all our lattices are given in Table~\ref{tab:RCS}. 
\begin{table}[h]
\begin{ruledtabular}
\begin{tabular}{lccc}
\textrm{ID} &   $Z_V$ & $Z_A$ & $Z_P/Z_S$  \\
\colrule
\textrm{A48} & 0.68700(15)& 0.7284(18)& 0.75170(29)\\
\textrm{B64} & 0.706354(54)& 0.74300(21)& 0.79007(30)\\
\textrm{C80} & 0.725440(33)& 0.75814(13)&  0.82326(20)\\
\textrm{D96} & 0.744132(31)& 0.773668(76)& 0.85131(11)  \\
\textrm{E112} & 0.758238(18)&  0.785418(72)& 0.87068(11)\\
\end{tabular}
\end{ruledtabular}
\caption{\small Renormalization constants used to compute the decay constants $f_{\eta_c}$ and $\bar f_{\eta_c}$ on the ensembles of Table~\ref{tab:simudetails}.
They are computed from Ward identities and the universality of renormalized matrix elements, as described in Ref.~\cite{ExtendedTwistedMass:2024nyi}. \label{tab:RCS}}
\end{table}
The decay constants are extracted from
\begin{align}
\label{dec.cst}
f_{\eta_c}^{\mathrm{reg}}
&= Z_{\mathrm{reg}}\frac{|Z_L^{\eta_c}|}{m_{\eta_c}}\,,
\qquad
\bar f_{\eta_c}^{\mathrm{reg}}
= \overline Z_{\mathrm{reg}}
\frac{|\overline Z_L^{\eta_c}|}{m_{\eta_c}^2}\,,
\end{align}
where
$Z_L^{\eta_c}=\langle0|A_0^{\rm bare}|\eta_c\rangle$
and
$\overline Z_L^{\eta_c}=\langle0|P^{\rm bare}|\eta_c\rangle$
are the bare local matrix elements. Using the masses extracted from the
plateaus~\eqref{eq:effmass} and
relations~\eqref{dec.cst}, we determine both decay
constants on each ensemble and for both valence
regularizations. The extraction of $f_{\eta_c}^{\rm TM}$ and $f_{\eta_{c}}^{\rm OS}$
is illustrated in Fig.~\ref{fig:1}.
%%%%%%%%%%%%%%%%%%%%
%%%%%%%%%%%%%%%%%%%%
The resulting values of the decay constants are given in Table~\ref{tab:fetac-raw}. 
\begin{table}[t]
\begin{ruledtabular}
\begin{tabular}{c|cc|cc}
\textrm{ID} &   $f_{\eta_c}^\mathrm{TM}$ & $f_{\eta_c}^\mathrm{OS}$ & $\bar f_{\eta_c}^\mathrm{\,TM}$ & $\bar f_{\eta_c}^\mathrm{\,OS}$ \\
\colrule
\textrm{A48} & 428.7(1.9)& 417.1(2.1)& 505.8(2.6)& 481.6(3.0)\\
\textrm{B64} & 419.9(6)& 409.4(6)& 474.3(7)& 453.6(7)\\
\textrm{C80} & 412.1(8)& 403.8(7)& 448.7(1.0)& 432.7(1.0)\\
\textrm{D96} & 408.1(6)& 402.1(6)& 431.8(7)& 420.3(7)\\
\textrm{E112} & 404.9(1.0)& 400.7(1.0)& 421.5(8)& 413.0(7)\\
\end{tabular}
\end{ruledtabular}
\caption{\small Decay constants $f_{\eta_c}$ and  $\bar f_{\eta_c}$ (in MeV) obtained on each of the lattices of Table~\ref{tab:simudetails}. 
 \label{tab:fetac-raw}}
\end{table}

At finite lattice spacing, the determinations of the
decay constant obtained from the axial-current and
pseudoscalar matrix elements, as well as from the TM
and OS regularizations, can differ by $\mathcal{O}(a^2)$
cutoff effects. The nonsinglet axial Ward identity
and the universality of the continuum limit require
all four determinations to converge to a common value.

\begin{figure}[t!]
\centering
\includegraphics[width=.98\linewidth]{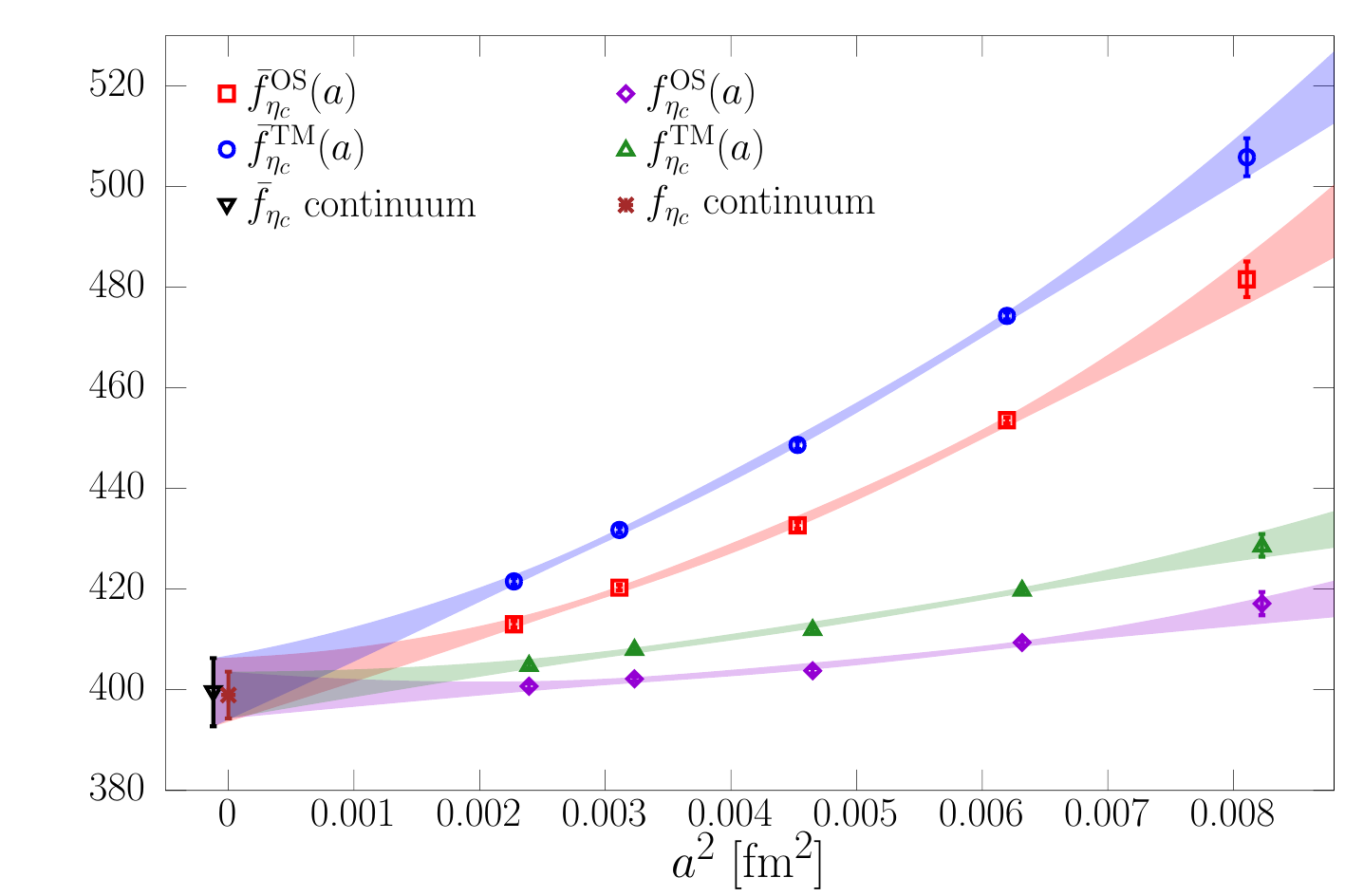}
\caption{\small 
Continuum extrapolation of the decay constants $f_{\eta_c}$ and $\bar f_{\eta_c}$ obtained with the TM and OS regularizations of the valence charm quark.
Note that the continuum-limit points are slightly offset in order to distinguish $f_{\eta_c}$ from $\bar f_{\eta_c}$. }
\label{fig:2} 
\end{figure}

To perform the continuum extrapolation, analogously
to Eq.~\eqref{eq:cont}, we use the ansatz
\begin{align}
\label{eq:cont-bis}
f_{\eta_c}^\mathrm{reg}(a) &=
f_{\eta_c} \left(
1 + A_2^\mathrm{reg} a^2
+ A_4^\mathrm{reg} a^4\right)\,,
\end{align}
where reg $=$ TM, OS. We perform several fits,
including fits in which the coarsest lattice is
excluded and fits that are either linear or quadratic in $a^2$. Analogous fits are performed for $\bar f_{\eta_c}^\mathrm{reg}(a)$, for which we also include fits cubic in $a^2$ owing to the larger cutoff effects observed in this case (see discussion below).
As for the form factor, the results of the various
fits are combined by means of Bayesian model
averaging (BAIC)~\cite{Neil:2022joj}, yielding
\begin{align}
&f_{\eta_c} = (398.9\pm 4.6)~\mathrm{MeV}\,,\\
&\bar f_{\eta_c} = (399.5\pm 6.8)~\mathrm{MeV}\,.
\end{align}
As shown in Fig.~\ref{fig:2}, the two independently
extrapolated determinations agree within their
uncertainties, as expected from the nonsinglet
axial Ward identity. This agreement provides
a consistency check of our continuum extrapolations. We also see from Fig.~\ref{fig:2} that the continuum extrapolation of $f_{\eta_c}$ is smoother than
that of $\bar f_{\eta_c}$.

We then repeat the analysis by performing a joint
continuum extrapolation of all four determinations,
imposing a common continuum limit while allowing
for independent discretization effects using the same fit variants and model-averaging prescription.
We obtain
\begin{align}
\label{eq:final_f}
f_{\eta_c} = (397.1\pm 3.5)~\mathrm{MeV}\,,
\end{align}
which we take as our final result.

The result in Eq.~\eqref{eq:final_f} improves
upon the previous lattice QCD determination obtained
with $N_\mathrm{f}=2$ dynamical twisted-mass Wilson
fermions without clover improvement~\cite{Becirevic:2013bsa}. Furthermore, it agrees with the results of two other extensive lattice QCD studies that used different regularizations of the quark action, namely $f_{\eta_c} = (397.5\pm 1.0)$~MeV~\cite{Hatton:2020qhk}, and $f_{\eta_c} = (394.4\pm 3.4)$~MeV~\cite{CLQCD:2024yyn}. Note also Ref.~\cite{Bailas:2018car}, in which the Wilson action with $N_\mathrm{f}=2$ was used and, by extrapolating the results obtained at two lattice spacings to the continuum limit, the authors reported $f_{\eta_c} = (387 \pm 4)$~MeV. 
%%%%%%%%%%%%%%%%%%%%
%%%%%%%%%%%%%%%%%%%%
\newpage
%%%%%% Bibliography %%%%%%

%%%%%%%%%%%%%%%%%%%%%
%%%%%%%%%%%%%%%%%%%%%

%%%%%%%%%%%%%%%%%%%%%
%%%%%%%%%%%%%%%%%%%%%

%%%%%%%%%%%%%%%%%%%%%%%%%%

\begin{thebibliography}{0}%
\makeatletter
\providecommand \@ifxundefined [1]{%
 \@ifx{#1\undefined}
}%
\providecommand \@ifnum [1]{%
 \ifnum #1\expandafter \@firstoftwo
 \else \expandafter \@secondoftwo
 \fi
}%
\providecommand \@ifx [1]{%
 \ifx #1\expandafter \@firstoftwo
 \else \expandafter \@secondoftwo
 \fi
}%
\providecommand \natexlab [1]{#1}%
\providecommand \enquote  [1]{``#1''}%
\providecommand \bibnamefont  [1]{#1}%
\providecommand \bibfnamefont [1]{#1}%
\providecommand \citenamefont [1]{#1}%
\providecommand \href@noop [0]{\@secondoftwo}%
\providecommand \href [0]{\begingroup \@sanitize@url \@href}%
\providecommand \@href[1]{\@@startlink{#1}\@@href}%
\providecommand \@@href[1]{\endgroup#1\@@endlink}%
\providecommand \@sanitize@url [0]{\catcode `\\12\catcode `\$12\catcode `\&12\catcode `\#12\catcode `\^12\catcode `\_12\catcode `\%12\relax}%
\providecommand \@@startlink[1]{}%
\providecommand \@@endlink[0]{}%
\providecommand \url  [0]{\begingroup\@sanitize@url \@url }%
\providecommand \@url [1]{\endgroup\@href {#1}{\urlprefix }}%
\providecommand \urlprefix  [0]{URL }%
\providecommand \Eprint [0]{\href }%
\providecommand \doibase [0]{http://dx.doi.org/}%
\providecommand \selectlanguage [0]{\@gobble}%
\providecommand \bibinfo  [0]{\@secondoftwo}%
\providecommand \bibfield  [0]{\@secondoftwo}%
\providecommand \translation [1]{[#1]}%
\providecommand \BibitemOpen [0]{}%
\providecommand \bibitemStop [0]{}%
\providecommand \bibitemNoStop [0]{.\EOS\space}%
\providecommand \EOS [0]{\spacefactor3000\relax}%
\providecommand \BibitemShut  [1]{\csname bibitem#1\endcsname}%
\let\auto@bib@innerbib\@empty
%</preamble>
\end{thebibliography}%


\begin{thebibliography}{99}

%\cite{Gaiser:1985ix}
\bibitem{Gaiser:1985ix}
J.~Gaiser, E.~D.~Bloom, F.~Bulos, G.~Godfrey, C.~M.~Kiesling, W.~S.~Lockman, M.~Oreglia, D.~L.~Scharre, C.~Edwards and R.~Partridge, \textit{et al.}
%``Charmonium Spectroscopy from Inclusive psi-prime and J/psi Radiative Decays,''
Phys. Rev. D \textbf{34} (1986), 711
doi:10.1103/PhysRevD.34.711
%219 citations counted in INSPIRE as of 23 Apr 2026


%\cite{Godfrey:1985xj}
\bibitem{Godfrey:1985xj}
S.~Godfrey and N.~Isgur,
%``Mesons in a Relativized Quark Model with Chromodynamics,''
Phys. Rev. D \textbf{32} (1985), 189-231
doi:10.1103/PhysRevD.32.189
%3516 citations counted in INSPIRE as of 23 Apr 2026


%\cite{Sucher:1978wq}
\bibitem{Sucher:1978wq}
J.~Sucher,
%``Magnetic Dipole Transitions in Atomic and Particle Physics,''
Rept. Prog. Phys. \textbf{41} (1978), 1781
doi:10.1088/0034-4885/41/11/002 ;
%70 citations counted in INSPIRE as of 23 Apr 2026
%\cite{Ganbold:2021nvj}
%\bibitem{Ganbold:2021nvj}
G.~Ganbold {\it et al},
%``Radiative transitions of charmonium states in the covariant confined quark model,''
Phys. Rev. D \textbf{104} (2021) no.9, 094048
doi:10.1103/PhysRevD.104.094048
[arXiv:2107.08774 [hep-ph]];
%19 citations counted in INSPIRE as of 26 Oct 2026%\cite{Issadykov:2025gkf}
%\cite{Pei:2025lny}
%\bibitem{Pei:2025lny}
S.~Y.~Pei {\it et al.},
%``Large relativistic corrections to nonrelativistic M1 transitions in heavy quarkonium,''
JHEP \textbf{03} (2026), 153
doi:10.1007/JHEP03(2026)153
[arXiv:2507.08228 [hep-ph]];
%1 citations counted in INSPIRE as of 26 Oct 2026
%\bibitem{Issadykov:2025gkf}
A.~Issadykov {\it et al},
%``Revisiting radiative transitions of charmonium states in a covariant confined quark model,''
Phys. Rev. D \textbf{112} (2025) no.9, 094041
doi:10.1103/g1sg-zvyx
[arXiv:2509.13657 [hep-ph]];
%4 citations counted in INSPIRE as of 26 Oct 2026
%\cite{Li:2019kpr}
%\bibitem{Li:2019kpr}
M.~Li, Y.~Li, P.~Maris and J.~P.~Vary,
%``Frame dependence of transition form factors in light-front dynamics,''
Phys. Rev. D \textbf{100} (2019) no.3, 036006
doi:10.1103/PhysRevD.100.036006
[arXiv:1906.07306 [nucl-th]].
%17 citations counted in INSPIRE as of 26 Oct 2026




%\cite{Khodjamirian:1983gd}
\bibitem{Khodjamirian:1983gd}
A.~Y.~Khodjamirian,
%``On the Calculation of $J/\psi \to \eta_c \gamma$ Width in {QCD},''
Sov. J. Nucl. Phys. \textbf{39} (1984), 614
EFI-651-41-83-YEREVAN;
%28 citations counted in INSPIRE as of 26 Oct 2026
%\cite{Beilin:1984pf}
%\bibitem{Beilin:1984pf}
V.~A.~Beilin and A.~V.~Radyushkin,
%``Quantum Chromodynamic Sum Rules and $J/\psi \to \eta_c \gamma$ Decay,''
Nucl. Phys. B \textbf{260} (1985), 61-78
doi:10.1016/0550-3213(85)90310-4 ;
%53 citations counted in INSPIRE as of 26 Oct 2026
%\cite{Guo:2019xqa}
%\bibitem{Guo:2019xqa}
S.~P.~Guo {\it et al},
%``Study of the radiative decay $J/\psi\rightarrow\eta_{c}+\gamma$ in light cone sum rules,''
Nucl. Phys. B \textbf{955} (2020), 115053
doi:10.1016/j.nuclphysb.2020.115053
[arXiv:1912.00836 [hep-ph]].
%8 citations counted in INSPIRE as of 26 Oct 2026

%\cite{CLEO:2008pln}
\bibitem{CLEO:2008pln}
R.~E.~Mitchell \textit{et al.} [CLEO],
%``J/psi and psi(2S) Radiative Decays to eta(c),''
Phys. Rev. Lett. \textbf{102} (2009), 011801
[erratum: Phys. Rev. Lett. \textbf{106} (2011), 159903]
doi:10.1103/PhysRevLett.102.011801
[arXiv:0805.0252 [hep-ex]].
%148 citations counted in INSPIRE as of 23 Apr 2026
 

%\cite{Anashin:2014wva}
\bibitem{Anashin:2014wva}
V.~V.~Anashin, V.~M.~Aulchenko, E.~M.~Baldin, A.~K.~Barladyan, A.~Y.~Barnyakov, M.~Y.~Barnyakov, S.~E.~Baru, I.~Y.~Basok, I.~V.~Bedny and A.~E.~Blinov, \textit{et al.}
%``Measurement of $J/\psi\to\gamma\eta_{\rm c}$ decay rate and $\eta_{\rm c}$ parameters at KEDR,''
Phys. Lett. B \textbf{738} (2014), 391-396
doi:10.1016/j.physletb.2014.09.064
[arXiv:1406.7644 [hep-ex]].
%27 citations counted in INSPIRE as of 23 Apr 2026

%\cite{ParticleDataGroup:2026mpi}
\bibitem{ParticleDataGroup:2026mpi}
F.~Takahashi \textit{et al.} [Particle Data Group],
%``Review of Particle Physics,''
Int. J. Mod. Phys. A \textbf{41} (2026) no.22, 2630011
doi:10.1142/s0217751x26300115
%313 citations counted in INSPIRE as of 16 Oct 2026


%\cite{BESIII:2024rex}
\bibitem{BESIII:2024rex}
M.~Ablikim \textit{et al.} [BESIII],
%``Observation of the charmonium decay $\eta_c\to\gamma\gamma$ in $J/\psi\to\gamma\eta_c$,''
Phys. Rev. Lett. \textbf{134} (2025) no.18, 181901
doi:10.1103/PhysRevLett.134.181901
[arXiv:2412.12998 [hep-ex]].
%5 citations counted in INSPIRE as of 23 Apr 2026

%\cite{BESIII:2025vdn}
\bibitem{BESIII:2025vdn}
M.~Ablikim \textit{et al.} [BESIII],
%``Study of the Magnetic Dipole Transition of J/{\ensuremath{\psi}}{\textrightarrow}{\ensuremath{\gamma}}{\ensuremath{\eta}}c via {\ensuremath{\eta}}c{\textrightarrow}pp{\textasciimacron},''
Phys. Rev. Lett. \textbf{136} (2026) no.5, 051901
doi:10.1103/r6yf-q6kv
[arXiv:2510.15247 [hep-ex]].
%1 citations counted in INSPIRE as of 23 Apr 2026


%\cite{Brambilla:2005zw}
\bibitem{pNRQCD}
N.~Brambilla, Y.~Jia and A.~Vairo,
%``Model-independent study of magnetic dipole transitions in quarkonium,''
Phys. Rev. D \textbf{73} (2006), 054005
doi:10.1103/PhysRevD.73.054005
[arXiv:hep-ph/0512369 [hep-ph]];
%163 citations counted in INSPIRE as of 26 Oct 2026
%\cite{Pineda:2013lta}
%\bibitem{Pineda:2013lta}
A.~Pineda and J.~Segovia,
%``Improved determination of heavy quarkonium magnetic dipole transitions in potential nonrelativistic QCD,''
Phys. Rev. D \textbf{87} (2013) no.7, 074024
doi:10.1103/PhysRevD.87.074024
[arXiv:1302.3528 [hep-ph]].
%67 citations counted in INSPIRE as of 26 Oct 2026


%\cite{Dudek:2006ej}
\bibitem{lattice-radiative-1}
  J.~J.~Dudek, R.~G.~Edwards and D.~G.~Richards,
  %``Radiative transitions in charmonium from lattice QCD,''
  Phys.\ Rev.\ D {\bf 73} (2006) 074507
  [hep-ph/0601137].
  %%CITATION = HEP-PH/0601137;%%


%\cite{Colquhoun:2023zbc}
\bibitem{Colquhoun:2023zbc}
B.~Colquhoun \textit{et al.} [HPQCD],
%``Precise determination of decay rates for {\ensuremath{\eta}}c{\textrightarrow}{\ensuremath{\gamma}}{\ensuremath{\gamma}}, J/{\ensuremath{\psi}}{\textrightarrow}{\ensuremath{\gamma}}{\ensuremath{\eta}}c, and J/{\ensuremath{\psi}}{\textrightarrow}{\ensuremath{\eta}}ce+e- from lattice QCD,''
Phys. Rev. D \textbf{108} (2023) no.1, 014513
doi:10.1103/PhysRevD.108.014513
[arXiv:2305.06231 [hep-lat]].
%39 citations counted in INSPIRE as of 26 Oct 2026

\bibitem{Donald:2012hpqcd}
G.~C.~Donald \textit{et al.} [HPQCD],
Phys. Rev. D \textbf{86} (2012), 094501,
doi:10.1103/PhysRevD.86.094501
[arXiv:1208.2855 [hep-lat]].


%\cite{Becirevic:2012dc}
\bibitem{Becirevic:2012dc}
D.~Becirevic and F.~Sanfilippo,
%``Lattice QCD study of the radiative decays $J/\psi\to \eta_c\gamma$ and $h_c\to \eta_c\gamma$,''
JHEP \textbf{01} (2013), 028
doi:10.1007/JHEP01(2013)028
[arXiv:1206.1445 [hep-lat]].
%107 citations counted in INSPIRE as of 21 Oct 2026

%\cite{BESIII:2026gtl}
\bibitem{BESIII:2026gtl}
M.~Ablikim \textit{et al.} [BESIII],
%``Observation of the electromagnetic Dalitz transition $J/ψ\to e^+ e^- η_c$,''
[arXiv:2610.09626 [hep-ex]].
%0 citations counted in INSPIRE as of 20 Oct 2026







%\cite{Meng:2026ckc}
\bibitem{Meng:2026ckc}
Y.~Meng, N.~Li, C.~Liu, H.~Yan, K.~L.~Zhang and X.~Z.~Zhang,
%``Lattice determination of the neutrino background for J/{\ensuremath{\psi}}{\textrightarrow}{\ensuremath{\gamma}}+invisible,''
Phys. Rev. D \textbf{114} (2026) no.1, 014524
doi:10.1103/3pm3-vmhh
[arXiv:2601.18209 [hep-lat]].
%1 citations counted in INSPIRE as of 16 Oct 2026


%\cite{Gattringer:2010zz}
\bibitem{Gattringer:2010zz}
C.~Gattringer and C.~B.~Lang,
%``Quantum chromodynamics on the lattice,''
Lect. Notes Phys. \textbf{788} (2010), 1-343
Springer, 2010,
ISBN 978-3-642-01849-7, 978-3-642-01850-3
doi:10.1007/978-3-642-01850-3
%489 citations counted in INSPIRE as of 20 Oct 2026


%\cite{Gusken:1989ad}
\bibitem{Gusken:1989ad}
S.~Gusken, U.~Low, K.~H.~Mutter, R.~Sommer, A.~Patel and K.~Schilling,
%``Nonsinglet Axial Vector Couplings of the Baryon Octet in Lattice {QCD},''
Phys. Lett. B \textbf{227} (1989), 266-269
doi:10.1016/S0370-2693(89)80034-6
%326 citations counted in INSPIRE as of 20 Oct 2026


%\cite{APE:1987ehd}
\bibitem{APE:1987ehd}
M.~Albanese \textit{et al.} [APE],
%``Glueball Masses and String Tension in Lattice QCD,''
Phys. Lett. B \textbf{192} (1987), 163-169
doi:10.1016/0370-2693(87)91160-9
%976 citations counted in INSPIRE as of 20 Oct 2026

%\cite{DiPalma:2024jsp}
\bibitem{DiPalma:2024jsp}
R.~Di Palma, G.~Gagliardi and F.~Sanfilippo,
%``Investigation of optimal smearing for mesons,''
PoS \textbf{LATTICE2023} (2024), 152
doi:10.22323/1.453.0152
%4 citations counted in INSPIRE as of 20 Oct 2026


%\cite{Becirevic:2025ocx}
\bibitem{Becirevic:2025ocx}
D.~Be{\v{c}}irevi{\'c}, R.~Di Palma, R.~Frezzotti, G.~Gagliardi, V.~Lubicz, F.~Sanfilippo and N.~Tantalo,
%``Lattice QCD determination of the radiative decay rates hc{\textrightarrow}{\ensuremath{\eta}}c{\ensuremath{\gamma}} and hb{\textrightarrow}{\ensuremath{\eta}}b{\ensuremath{\gamma}},''
Phys. Rev. D \textbf{112} (2025) no.3, 034505
doi:10.1103/ysxn-sxj7
[arXiv:2504.16807 [hep-lat]].
%5 citations counted in INSPIRE as of 20 Oct 2026

%\cite{Becirevic:2025idm}
\bibitem{Becirevic:2025idm}
D.~Be{\v{c}}irevi{\'c}, R.~Di Palma, R.~Frezzotti, G.~Gagliardi, V.~Lubicz, F.~Sanfilippo and N.~Tantalo,
%``Lattice QCD study of the {\ensuremath{\chi}}c1{\textrightarrow}J/{\ensuremath{\psi}}{\ensuremath{\gamma}} decay,''
Phys. Lett. B \textbf{868} (2025), 139811
doi:10.1016/j.physletb.2025.139811
[arXiv:2506.17030 [hep-lat]].
%3 citations counted in INSPIRE as of 20 Oct 2026

%\cite{Becirevic:2026gaf}
\bibitem{Becirevic:2026gaf}
D.~Be{\v{c}}irevi{\'c}, R.~Di Palma, R.~Frezzotti, G.~Gagliardi, V.~Lubicz, F.~Sanfilippo and N.~Tantalo,
%``Charmonium radiative transitions to dileptons from lattice QCD: The case of hc{\textrightarrow}{\ensuremath{\eta}}c{\ensuremath{\ell}}+{\ensuremath{\ell}}- and {\ensuremath{\chi}}c1{\textrightarrow}J/{\ensuremath{\psi}}{\ensuremath{\ell}}+{\ensuremath{\ell}}-,''
Phys. Rev. D \textbf{114} (2026) no.5, 054503
doi:10.1103/bkbz-5wc3
[arXiv:2604.15256 [hep-lat]];



%\cite{deDivitiis:2004kq}
\bibitem{deDivitiis:2004kq}
G.~M.~de Divitiis, R.~Petronzio and N.~Tantalo,
%``On the discretization of physical momenta in lattice QCD,''
Phys. Lett. B \textbf{595} (2004), 408-413
doi:10.1016/j.physletb.2004.06.035
[arXiv:hep-lat/0405002 [hep-lat]];
%209 citations counted in INSPIRE as of 16 Oct 2026
%\cite{Bedaque:2004kc}
\bibitem{Bedaque:2004kc}
P.~F.~Bedaque,
%``Aharonov-Bohm effect and nucleon nucleon phase shifts on the lattice,''
Phys. Lett. B \textbf{593} (2004), 82-88
doi:10.1016/j.physletb.2004.04.045
[arXiv:nucl-th/0402051 [nucl-th]];
%282 citations counted in INSPIRE as of 16 Oct 2026
%\cite{Sachrajda:2004mi}
\bibitem{Sachrajda:2004mi}
C.~T.~Sachrajda and G.~Villadoro,
%``Twisted boundary conditions in lattice simulations,''
Phys. Lett. B \textbf{609} (2005), 73-85
doi:10.1016/j.physletb.2005.01.033
[arXiv:hep-lat/0411033 [hep-lat]].
%321 citations counted in INSPIRE as of 16 Oct 2026

%\cite{Frezzotti:2003ni}
\bibitem{Frezzotti:2003ni}
R.~Frezzotti and G.~C.~Rossi,
%``Chirally improving Wilson fermions. 1. O(a) improvement,''
JHEP \textbf{08} (2004), 007
doi:10.1088/1126-6708/2004/08/007
[arXiv:hep-lat/0306014 [hep-lat]].
%608 citations counted in INSPIRE as of 26 Oct 2026


%\cite{Frezzotti:2004wz}
\bibitem{Frezzotti:2004wz}
R.~Frezzotti and G.~C.~Rossi,
%``Chirally improving Wilson fermions. II. Four-quark operators,''
JHEP \textbf{10} (2004), 070
doi:10.1088/1126-6708/2004/10/070
[arXiv:hep-lat/0407002 [hep-lat]].
%298 citations counted in INSPIRE as of 26 Oct 2026



%\cite{ExtendedTwistedMass:2024nyi}
\bibitem{ExtendedTwistedMass:2024nyi}
C.~Alexandrou \textit{et al.} [Extended Twisted Mass],
%``Strange and charm quark contributions to the muon anomalous magnetic moment in lattice QCD with twisted-mass fermions,''
Phys. Rev. D \textbf{111} (2025) no.5, 054502
doi:10.1103/PhysRevD.111.054502
[arXiv:2411.08852 [hep-lat]].
%75 citations counted in INSPIRE as of 15 Oct 2026


%\cite{Sheikholeslami:1985ij}
\bibitem{Sheikholeslami:1985ij}
B.~Sheikholeslami and R.~Wohlert,
%``Improved Continuum Limit Lattice Action for QCD with Wilson Fermions,''
Nucl. Phys. B \textbf{259} (1985), 572
doi:10.1016/0550-3213(85)90002-1
%1454 citations counted in INSPIRE as of 26 Oct 2026

%\cite{Neil:2022joj}
\bibitem{Neil:2022joj}
E.~T.~Neil and J.~W.~Sitison,
%``Improved information criteria for Bayesian model averaging in lattice field theory,''
Phys. Rev. D \textbf{109} (2024) no.1, 014510
doi:10.1103/PhysRevD.109.014510
[arXiv:2208.14983 [stat.ME]].
%72 citations counted in INSPIRE as of 15 Oct 2026

%\cite{Hatton:2020qhk}
\bibitem{Hatton:2020qhk}
D.~Hatton \textit{et al.} [HPQCD],
%``Charmonium properties from lattice $QCD$+QED : Hyperfine splitting, $J/\psi$ leptonic width, charm quark mass, and $a^c_\mu$,''
Phys. Rev. D \textbf{102} (2020) no.5, 054511
doi:10.1103/PhysRevD.102.054511
[arXiv:2005.01845 [hep-lat]].
%119 citations counted in INSPIRE as of 16 Oct 2026

%\cite{DeTar:2018uko}
\bibitem{DeTar:2018uko}
C.~DeTar \textit{et al.} [Fermilab Lattice and MILC],
%``Splittings of low-lying charmonium masses at the physical point,''
Phys. Rev. D \textbf{99} (2019) no.3, 034509
doi:10.1103/PhysRevD.99.034509
[arXiv:1810.09983 [hep-lat]].
%20 citations counted in INSPIRE as of 16 Oct 2026


%\cite{CLQCD:2024yyn}
\bibitem{CLQCD:2024yyn}
H.~Y.~Du \textit{et al.} [CLQCD],
%``Charmed meson masses and decay constants in the continuum limit from the tadpole improved clover ensembles,''
Phys. Rev. D \textbf{111} (2025) no.5, 054504
doi:10.1103/PhysRevD.111.054504
[arXiv:2408.03548 [hep-lat]].
%35 citations counted in INSPIRE as of 16 Oct 2026



%\cite{Yang:2014sea}
\bibitem{Yang:2014sea}
Y.~B.~Yang, Y.~Chen, A.~Alexandru, S.~J.~Dong, T.~Draper, M.~Gong, F.~X.~Lee, A.~Li, K.~F.~Liu and Z.~Liu, \textit{et al.}
%``Charm and strange quark masses and $f_{D_s}$ from overlap fermions,''
Phys. Rev. D \textbf{92} (2015) no.3, 034517
doi:10.1103/PhysRevD.92.034517
[arXiv:1410.3343 [hep-lat]].
%102 citations counted in INSPIRE as of 16 Oct 2026



%\cite{Urrea-Nino:2025afu}
\bibitem{Urrea-Nino:2025afu}
J.~A.~Urrea-Ni{\~n}o, R.~H{\"o}llwieser, F.~Knechtli, T.~Korzec, J.~Finkenrath and M.~Peardon,
%``S-wave flavor-singlet meson mixing in QCD with light and charm quarks,''
Phys. Rev. D \textbf{112} (2025) no.7, 7
doi:10.1103/tcbk-x4f1
[arXiv:2506.22132 [hep-lat]].
%8 citations counted in INSPIRE as of 16 Oct 2026








%\cite{Meng:2024axn}
\bibitem{Meng:2024axn}
Y.~Meng, C.~Liu, T.~Wang and H.~Yan,
%``Lattice study of J/{\ensuremath{\psi}}{\textrightarrow}{\ensuremath{\gamma}}{\ensuremath{\eta}}c using a method without momentum extrapolation,''
Phys. Rev. D \textbf{111} (2025) no.1, 014508
doi:10.1103/PhysRevD.111.014508
[arXiv:2411.04415 [hep-lat]].
%12 citations counted in INSPIRE as of 25 Oct 2026



%\cite{Gui:2019dtm}
\bibitem{Gui:2019dtm}
L.~C.~Gui, J.~M.~Dong, Y.~Chen and Y.~B.~Yang,
%``Study of the pseudoscalar glueball in $J/\psi$ radiative decays,''
Phys. Rev. D \textbf{100} (2019) no.5, 054511
doi:10.1103/PhysRevD.100.054511
[arXiv:1906.03666 [hep-lat]].
%68 citations counted in INSPIRE as of 25 Oct 2026


%\cite{Hansen:2019idp}
\bibitem{Hansen:2019idp}
M.~Hansen, A.~Lupo and N.~Tantalo,
%``Extraction of spectral densities from lattice correlators,''
Phys. Rev. D \textbf{99} (2019) no.9, 094508
doi:10.1103/PhysRevD.99.094508
[arXiv:1903.06476 [hep-lat]].
%199 citations counted in INSPIRE as of 18 Dec 2026

%\cite{Schaaf:2026ivq}
\bibitem{Schaaf:2026ivq}
M.~C.~Schaaf and A.~Vairo,
%``Extraction of charmonium branching fractions from $J/\psi \to \gamma \eta_c$ radiative decays,''
[arXiv:2606.19902 [hep-ph]]; 
%0 citations counted in INSPIRE as of 09 Jul 2026
%\cite{Wang:2024rmc}
%\bibitem{Wang:2024rmc}
T.~Wang, X.~Wang, G.~Liao and K.~Zhu,
%``Line shape of the J/{\ensuremath{\psi}}{\textrightarrow}{\ensuremath{\gamma}}{\ensuremath{\eta}}c decay,''
Phys. Rev. D \textbf{111} (2025) no.1, 016030
doi:10.1103/PhysRevD.111.016030
[arXiv:2411.01984 [hep-ph]];
%0 citations counted in INSPIRE as of 26 Oct 2026
%\cite{Segovia:2021bjb}
%\bibitem{Segovia:2021bjb}
J.~Segovia and J.~Tarr{\'u}s Castell{\`a},
%``Line shape and the experimental determination of the $J/\psi \to \gamma\eta_c$ branching fraction,''
Phys. Rev. D \textbf{104} (2021) no.7, 074032
doi:10.1103/PhysRevD.104.074032
[arXiv:2106.15203 [hep-ph]].
%6 citations counted in INSPIRE as of 26 Oct 2026




%\cite{Gu:2019qwo}
\bibitem{Gu:2019qwo}
L.~M.~Gu, H.~B.~Li, X.~X.~Ma and M.~Z.~Yang,
%``Study of the electromagnetic Dalitz decays $\psi(\Upsilon) \to \eta_{c}(\eta_{b}) l^{+} l^{-}$,''
Phys. Rev. D \textbf{100} (2019) no.1, 016018
doi:10.1103/PhysRevD.100.016018
[arXiv:1904.06085 [hep-ph]].
%18 citations counted in INSPIRE as of 21 Oct 2026

%\cite{Husek:2015sma}
\bibitem{Husek:2015sma}
T.~Husek, K.~Kampf and J.~Novotny,
%``Radiative corrections to the Dalitz decay $\pi^0\to e^+e^-\gamma$ revisited,''
Phys. Rev. D \textbf{92} (2015) no.5, 054027
doi:10.1103/PhysRevD.92.054027
[arXiv:1504.06178 [hep-ph]];
%61 citations counted in INSPIRE as of 27 Oct 2026


%\cite{BESIII:2020sdo}
\bibitem{BESIII:2020sdo}
M.~Ablikim \textit{et al.} [BESIII],
%``Search for the decay $J/\psi\to\gamma + \rm {invisible}$,''
Phys. Rev. D \textbf{101} (2020) no.11, 112005
doi:10.1103/PhysRevD.101.112005
[arXiv:2003.05594 [hep-ex]].
%33 citations counted in INSPIRE as of 27 Oct 2026



%\cite{Bondarenko:2018ptm}
\bibitem{Bondarenko:2018ptm}
K.~Bondarenko, A.~Boyarsky, D.~Gorbunov and O.~Ruchayskiy,
%``Phenomenology of GeV-scale Heavy Neutral Leptons,''
JHEP \textbf{11} (2018), 032
doi:10.1007/JHEP11(2018)032
[arXiv:1805.08567 [hep-ph]];
%304 citations counted in INSPIRE as of 27 Oct 2026
%\cite{Abdullahi:2022jlv}
%\bibitem{Abdullahi:2022jlv}
A.~M.~Abdullahi, \textit{et al.}
%``The present and future status of heavy neutral leptons,''
J. Phys. G \textbf{50} (2023) no.2, 020501
doi:10.1088/1361-6471/ac98f9
[arXiv:2203.08039 [hep-ph]].
%360 citations counted in INSPIRE as of 27 Oct 2026


%\cite{Li:2021phq}
\bibitem{Li:2021phq}
T.~Li, X.~D.~Ma, M.~A.~Schmidt and R.~J.~Zhang,
%``Implication of J/{\ensuremath{\psi}}{\textrightarrow}({\ensuremath{\gamma}}+)invisible for the effective field theories of neutrino and dark matter,''
Phys. Rev. D \textbf{104} (2021) no.3, 035024
doi:10.1103/PhysRevD.104.035024
[arXiv:2104.01780 [hep-ph]].
%10 citations counted in INSPIRE as of 27 Oct 2026

%\cite{Fernandez:2014eja}
\bibitem{Fernandez:2014eja}
N.~Fernandez, J.~Kumar, I.~Seong and P.~Stengel,
%``Complementary Constraints on Light Dark Matter from Heavy Quarkonium Decays,''
Phys. Rev. D \textbf{90} (2014) no.1, 015029
doi:10.1103/PhysRevD.90.015029
[arXiv:1404.6599 [hep-ph]].
%23 citations counted in INSPIRE as of 27 Oct 2026

%\cite{Fernandez:2015klv}
\bibitem{Fernandez:2015klv}
N.~Fernandez, I.~Seong and P.~Stengel,
%``Constraints on Light Dark Matter from Single-Photon Decays of Heavy Quarkonium,''
Phys. Rev. D \textbf{93} (2016) no.5, 054023
doi:10.1103/PhysRevD.93.054023
[arXiv:1511.03728 [hep-ph]].
%14 citations counted in INSPIRE as of 27 Oct 2026


%\cite{Calibbi:2022ddo}
\bibitem{Calibbi:2022ddo}
L.~Calibbi, T.~Li, X.~Marcano and M.~A.~Schmidt,
%``Indirect constraints on lepton-flavor-violating quarkonium decays,''
Phys. Rev. D \textbf{106} (2022) no.11, 115039
doi:10.1103/PhysRevD.106.115039
[arXiv:2207.10913 [hep-ph]].
%22 citations counted in INSPIRE as of 27 Oct 2026

%\cite{Jansen:2009xp}
\bibitem{Jansen:2009xp}
K.~Jansen and C.~Urbach,
%``tmLQCD: A Program suite to simulate Wilson Twisted mass Lattice QCD,''
Comput. Phys. Commun. \textbf{180} (2009), 2717-2738
doi:10.1016/j.cpc.2009.05.016
[arXiv:0905.3331 [hep-lat]].
%135 citations counted in INSPIRE as of 26 Oct 2026


%\cite{Abdel-Rehim:2013wba}
\bibitem{Abdel-Rehim:2013wba}
A.~Abdel-Rehim, F.~Burger, A.~Deuzeman, K.~Jansen, B.~Kostrzewa, L.~Scorzato and C.~Urbach,
%``Recent developments in the tmLQCD software suite,''
PoS \textbf{LATTICE2013} (2014), 414
doi:10.22323/1.187.0414
[arXiv:1311.5495 [hep-lat]].
%56 citations counted in INSPIRE as of 26 Oct 2026


%\cite{Deuzeman:2013xaa}
\bibitem{Deuzeman:2013xaa}
A.~Deuzeman, K.~Jansen, B.~Kostrzewa and C.~Urbach,
%``Experiences with OpenMP in tmLQCD,''
PoS \textbf{LATTICE2013} (2014), 416
doi:10.22323/1.187.0416
[arXiv:1311.4521 [hep-lat]].
%48 citations counted in INSPIRE as of 26 Oct 2026



%\cite{Kostrzewa:2022hsv}
\bibitem{Kostrzewa:2022hsv}
B.~Kostrzewa \textit{et al.} [ETM],
%``Twisted mass ensemble generation on GPU machines,''
PoS \textbf{LATTICE2022} (2023), 340
doi:10.22323/1.430.0340
[arXiv:2212.06635 [hep-lat]].
%30 citations counted in INSPIRE as of 26 Oct 2026


%\cite{Deuzeman:2011wz}
\bibitem{Deuzeman:2011wz}
A.~Deuzeman \textit{et al.} [ETM],
%``Lemon: an MPI parallel I/O library for data encapsulation using LIME,''
Comput. Phys. Commun. \textbf{183} (2012), 1321-1335
doi:10.1016/j.cpc.2012.01.016
[arXiv:1106.4177 [hep-lat]].
%45 citations counted in INSPIRE as of 26 Oct 2026


%\cite{Frommer:2013fsa}
\bibitem{Frommer:2013fsa}
A.~Frommer, K.~Kahl, S.~Krieg, B.~Leder and M.~Rottmann,
%``Adaptive Aggregation-Based Domain Decomposition Multigrid for the Lattice Wilson--Dirac Operator,''
SIAM J. Sci. Comput. \textbf{36} (2014) no.4, A1581-A1608
doi:10.1137/130919507
[arXiv:1303.1377 [hep-lat]].
%199 citations counted in INSPIRE as of 26 Oct 2026


%\cite{Alexandrou:2016izb}
\bibitem{Alexandrou:2016izb}
C.~Alexandrou, S.~Bacchio, J.~Finkenrath, A.~Frommer, K.~Kahl and M.~Rottmann,
%``Adaptive Aggregation-based Domain Decomposition Multigrid for Twisted Mass Fermions,''
Phys. Rev. D \textbf{94} (2016) no.11, 114509
doi:10.1103/PhysRevD.94.114509
[arXiv:1610.02370 [hep-lat]].
%108 citations counted in INSPIRE as of 26 Oct 2026


%\cite{Bacchio:2017pcp}
\bibitem{Bacchio:2017pcp}
S.~Bacchio, C.~Alexandrou and J.~Finkenrath,
%``Multigrid accelerated simulations for Twisted Mass fermions,''
EPJ Web Conf. \textbf{175} (2018), 02002
doi:10.1051/epjconf/201817502002
[arXiv:1710.06198 [hep-lat]].
%31 citations counted in INSPIRE as of 26 Oct 2026


%\cite{Alexandrou:2018wiv}
\bibitem{Alexandrou:2018wiv}
C.~Alexandrou, S.~Bacchio and J.~Finkenrath,
%``Multigrid approach in shifted linear systems for the non-degenerated twisted mass operator,''
Comput. Phys. Commun. \textbf{236} (2019), 51-64
doi:10.1016/j.cpc.2018.10.013
[arXiv:1805.09584 [hep-lat]].
%41 citations counted in INSPIRE as of 26 Oct 2026


%\cite{Schrock:2015gik}
\bibitem{Schrock:2015gik}
M.~Schr{\"o}ck, S.~Simula and A.~Strelchenko,
%``Accelerating Twisted Mass LQCD with QPhiX,''
PoS \textbf{LATTICE2015} (2016), 030
doi:10.22323/1.251.0030
[arXiv:1510.08879 [hep-lat]].
%16 citations counted in INSPIRE as of 26 Oct 2026


%\cite{Clark:2009wm}
\bibitem{Clark:2009wm}
M.~A.~Clark \textit{et al.} [QUDA],
%``Solving Lattice QCD systems of equations using mixed precision solvers on GPUs,''
Comput. Phys. Commun. \textbf{181} (2010), 1517-1528
doi:10.1016/j.cpc.2010.05.002
[arXiv:0911.3191 [hep-lat]].
%523 citations counted in INSPIRE as of 26 Oct 2026


%\cite{Babich:2011np}
\bibitem{Babich:2011np}
R.~Babich \textit{et al.} [QUDA],
%``Scaling lattice QCD beyond 100 GPUs,''
doi:10.1145/2063384.2063478
[arXiv:1109.2935 [hep-lat]].
%222 citations counted in INSPIRE as of 26 Oct 2026


%\cite{Clark:2016rdz}
\bibitem{Clark:2016rdz}
M.~A.~Clark \textit{et al.} [QUDA],
%``Accelerating lattice QCD multigrid on GPUs using fine-grained parallelization,''
doi:10.5555/3014904.3014995
[arXiv:1612.07873 [hep-lat]].
%150 citations counted in INSPIRE as of 26 Oct 2026







%\cite{Becirevic:2013bsa}
\bibitem{Becirevic:2013bsa}
D.~Be{\v{c}}irevi{\'c}, G.~Duplan{\v{c}}i{\'c}, B.~Klajn, B.~Meli{\'c} and F.~Sanfilippo,
%``Lattice QCD and QCD sum rule determination of the decay constants of $\eta_c$, J/$\psi$ and $h_c$ states,''
Nucl. Phys. B \textbf{883} (2014), 306-327
doi:10.1016/j.nuclphysb.2014.03.024
[arXiv:1312.2858 [hep-ph]].
%145 citations counted in INSPIRE as of 25 Oct 2026


%\cite{Bailas:2018car}
\bibitem{Bailas:2018car}
G.~Bailas, B.~Blossier and V.~Mor{\'e}nas,
%``Some hadronic parameters of charmonia in $\boldsymbol{N_{\text{f}}=2}$ lattice QCD,''
Eur. Phys. J. C \textbf{78} (2018) no.12, 1018
doi:10.1140/epjc/s10052-018-6495-4
[arXiv:1803.09673 [hep-lat]].
%17 citations counted in INSPIRE as of 25 Oct 2026



\end{thebibliography}
\end{document}